\documentclass[11pt]{article}
\usepackage[letterpaper,textwidth=32pc,textheight=9in,centering]{geometry}
\usepackage{amsmath}
\usepackage[T1]{fontenc}
\usepackage{newtxtext,newtxmath}
\usepackage{graphicx}
\usepackage{booktabs}
\usepackage{multirow}
\usepackage[table,dvipsnames]{xcolor}
\usepackage[authoryear,round]{natbib}
\usepackage{subcaption}
\usepackage[font=small,labelfont=bf,labelsep=period]{caption}
\usepackage{siunitx}
\usepackage{placeins}
\usepackage{authblk}

\usepackage[hidelinks]{hyperref}
\usepackage[capitalize]{cleveref}

\numberwithin{equation}{section}
\newcommand\Rey{\mbox{\textit{Re}}}
\newcommand{\bp}{\text{BP}}
\newcommand{\fts}{\text{FTS}}
\newcommand{\inj}{\text{inj}}
\newcommand{\mcc}[2]{\multicolumn{#1}{c}{#2}}
\newcommand\blfootnote[1]{%
  \begingroup
  \renewcommand\thefootnote{}\footnote{#1}%
  \addtocounter{footnote}{-1}%
  \endgroup
}
\newenvironment{bmhead}[1][]{\par\medskip\noindent\textbf{#1.}\ }{\par}

\title{Theoretical Analysis of Slender Channel Flows\\with Transverse Injection}
\author[1]{Vinicius M. Sauer\thanks{Corresponding author: \href{mailto:vmsauer@csun.edu}{vmsauer@csun.edu}}}
\author[1]{Cole Millett}
\author[2]{Samuel Darr}
\author[3]{Matthew Taliaferro}
\affil[1]{Department of Mechanical Engineering, California State University, Northridge, CA, USA}
\affil[2]{Launch Systems Division, The Aerospace Corporation, El Segundo, CA, USA}
\affil[3]{Fluid Mechanics Department, The Aerospace Corporation, El Segundo, CA, USA}
\date{}

\begin{document}
\maketitle

\blfootnote{Approved for Public Release.  OTR 2027-00092}

\begin{abstract}
The hydrodynamics of viscous flow in slender geometries with transverse mass injection is a fundamental problem with important implications for advanced aerospace fluid management systems, particularly screen-channel liquid acquisition devices (SC-LADs). In channels with a constant cross-sectional area, continuous mass injection increases longitudinal momentum and can create pressure differences across the porous screen that approach its capillary bubble-point pressure. To address this, varying-area channels are examined to modify the competing effects of mass addition and longitudinal area change. Existing engineering models often use empirical velocity profiles calibrated for straight channels, but their applicability when injection occurs alongside wall convergence or divergence remains unestablished. This study combines porous-channel and slender-channel theories in two stages. For a given uniform injection, the slender equations are simplified at each longitudinal position into a local-similarity ordinary differential equation with fixed coefficients. The resulting outlet velocity profile then closes a Kármán-Pohlhausen momentum equation coupled with a Darcy-Forchheimer law that accounts for pressure-dependent injection. This local equation recovers the parallel-wall Berman problem and the impermeable slender-wedge problem as special limiting cases. However, when tapering and injection occur simultaneously, neglecting the evolution of the longitudinal profile remains an approximation. Comparisons with classical solutions, published straight-channel measurements, and two-dimensional simulations show that the model captures the main trends in velocity and pressure in the cases studied. Within the examined family of fixed-outlet-height and fixed-exit-flow conditions, channel convergence shifts part of the injection upstream, reducing the maximum screen pressure difference, whereas channel divergence shifts the injection towards the outlet.
\end{abstract}

\section{Introduction}\label{sec:intro}
Internal flows in slender geometries subjected to transverse mass injection constitute a canonical configuration in fluid mechanics. These configurations simplify the analysis of complex boundary-driven flows by systematically reducing the governing equations while preserving the intricate physics associated with non-parallel streamlines and vorticity generation at permeable boundaries. In practical applications, this fundamental configuration appears in advanced aerospace systems for in-space propellant management and refueling operations~\citep{kudlac_screen_2006}, commonly known as screen-channel liquid acquisition devices (SC-LADs).

\begin{figure}
    \centering
    \begin{subfigure}{0.46\textwidth}
        \centering
        \includegraphics{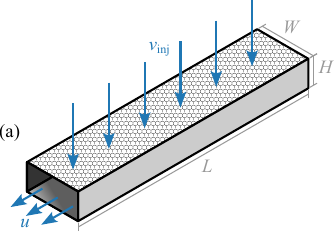}
    \end{subfigure}
    \hspace{0em}
    \begin{subfigure}{0.46\textwidth}
        \centering
        \includegraphics{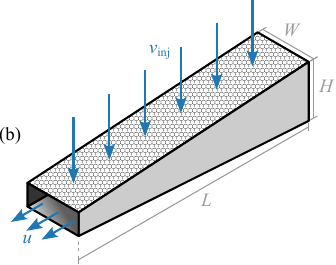}
    \end{subfigure}
    \caption{Schematic representation of channels with transverse injection. (a)~Straight channel; (b)~Varying height channel (converging).}
    \label{fig:channels}
\end{figure}

Typically, these devices consist of high-aspect-ratio rectangular channels positioned within a propellant storage tank. Each channel comprises four solid walls and two faces that permit fluid flow: one open face at the channel end and one screened face located at the upper wall, as shown in \cref{fig:channels}a. During operation below the capillary limit, liquid propellant is drawn through the wetted screen and transported longitudinally toward the open face. The design and successful operation of these devices are governed by a relevant operating threshold known as the bubble point pressure ($\Delta P_\bp$), which represents the capillary limit of the screen. This limit is defined by the Young-Laplace equation,

\begin{equation}
    \Delta P_\bp = \frac{4 \sigma \cos\theta}{D_p}
\end{equation}
where $\sigma$ is the surface tension, $\theta$ is the effective contact angle, and $D_P$ is the effective pore diameter. If the local pressure difference across the wetted screen, $\Delta P_{\fts} = P_0 - p$ (where $P_0$ and $p$ are the reservoir and local pressures, respectively), exceeds this limit, ullage gas can overcome the capillary barrier and penetrate the screen. In a standard constant-area channel, continuous mass injection accumulates longitudinal momentum and can bring the maximum local screen pressure difference close to this capillary limit.

To address this limitation, the present work investigates varying-area, or tapered, channels as a geometric approach to modify the pressure drop. Expanding the channel cross-section can locally oppose the convective acceleration induced by mass injection, whereas contraction can enhance it; pressure-dependent injection also redistributes the wall flux, so the net effect must be determined from the coupled solution. Modeling these flows requires combining two mature but distinct bodies of theoretical fluid mechanics: porous-channel theory for mass injection and slender-channel theory for varying geometries.

The mathematical description of flows with uniform porosity and cross-sections is grounded in a well-established literature. The work of \citet{berman_laminar_1953} serves as the foundation for this analysis. Berman analytically reduced the Navier-Stokes equations to a single fourth-order ordinary differential equation governed by a wall Reynolds number ($\Rey_w$), obtaining perturbation solutions for low Reynolds numbers ($\Rey_w \ll 1$). \citet{sellars_laminar_1955} extended the analysis to high-Reynolds-number conditions, observing that injection creates an inviscid core flow. Building on this, \citet{yuan_further_1956} used perturbation methods for high-velocity suction and injection, demonstrating that transverse momentum skews the longitudinal velocity profile. This underlying physics was further investigated by \citet{morduchow_laminar_1957}, who employed the method of averages to approximate the profile behavior over the full range of injection rates. Subsequent studies expanded on these boundary conditions and geometries; \citet{donoughe_analysis_1956} solved Berman's equation for a channel with a single porous wall, whereas \citet{eckert_velocity_1957} explored semi-porous channels at higher velocities. Challenges encountered in these velocity regimes were addressed by \citet{white_laminar_1958}, who provided the complete solution for a uniformly porous tube. Further extensions incorporated external body forces; \citet{terrill_laminar_1964,terrill_laminar_1965a,terrill_laminar_1965b} extended the framework to study magneto-hydrodynamics, identifying that the pressure drop across the channel increases with injection.

Fluid dynamics becomes more complex when injection is not uniform but pressure-dependent. \citet{galowin_investigation_1974} addressed this by using the Kármán-Pohlhausen integral technique to reduce the governing partial differential equations to an ordinary differential equation for pressure distribution. They assumed a fixed Hagen-Poiseuille parabolic velocity profile to close the integral equations. \citet{haldenwang_laminar_2007} later extended this work by considering additional velocity profiles, finding that the resulting error was small relative to numerical results, and by theoretically exploring the phenomenon of crossflow reversal under specific pressure conditions.

Along the development of porous-wall solutions, significant theoretical progress was made in analyzing internal flows with varying cross sections. The treatment of such flows falls under slender-channel theory, which applies when the channel length is much larger than its height ($L/H \gg 1$) and the wall slope remains small. \citet{williams_viscous_1963} established the seminal framework, deriving a set of equations of motion for viscous flow in slender channels. Williams showed that for slender geometries the transverse pressure gradient is negligible ($\partial p/\partial y \simeq 0$), making the equations formally equivalent to boundary-layer equations. This allowed for the analysis of non-parallel flows -- similar to the Jeffery-Hamel class investigated by \citet{millsaps_thermal_1953} -- within a framework that supports slow longitudinal variations in channel height. \citet{smith_similar_1965} extended the use of similarity solutions, investigating internal flows perturbed by wall suction or injection. Smith provided a theoretical link by examining similarity transformations that accommodate both geometric variation and wall suction or injection. \citet{balmer_similarity_1971} generalized this further by applying similarity techniques to non-Newtonian fluids in converging and diverging channels. More recently, the mathematical rigor of these slowly varying flows was formalized by \citet{daniels_high_1979}, and subsequently by \citet{vandyke_slow_1987}, who established the perturbation method required to treat variations in continuous mechanics. This theoretical foundation confirms that the slender-channel approximation is a mathematically valid tool for analyzing tapered systems, provided the taper angle remains small.

Despite this theoretical history, modern engineering models have struggled to fully integrate these fundamental insights. \citet{hartwig_analytical_2014} developed a momentum-integral model. In a subsequent study, \citet{darr_hydrodynamic_2017} identified a closure problem: the assumption of a Poiseuille velocity profile led to inaccuracies at high injection rates because it failed to capture the profile skewing associated with transverse momentum addition. To resolve this, Darr et al. replaced the Poiseuille profile with an empirical polynomial fit derived from hydrogen-bubble visualization experiments. While effective in the calibrated straight-channel cases, the transferability of those coefficients to varying-area channels is not established because mass injection and wall convergence or divergence deform the profile simultaneously.

The present work seeks to bridge this gap by replacing the geometry-independent empirical velocity-shape fit with a profile obtained from the reduced flow equations. We combine Williams's slender-channel theory with the injection physics established by Berman. A frozen-coefficient local-similarity problem provides profiles that account for taper and prescribed injection at selected longitudinal positions, and an outlet profile closes a Kármán-Pohlhausen model for pressure-dependent injection. This approach removes the need to fit a new velocity-shape polynomial for the tapered cases, while retaining the empirical Darcy-Forchheimer coefficients required to represent the porous screen.

\section{Theoretical Model\label{sec:theory}}
\begin{figure}
    \centering
    \includegraphics{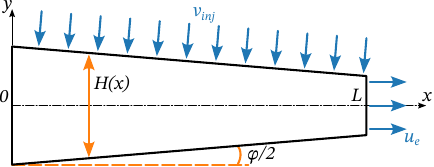}
    \caption{Schematic representation of a converging slender channel with wall injection.}
    \label{fig:schematic}
\end{figure}

The physical system under consideration is a steady, incompressible, viscous flow in a semi-porous duct with a variable cross-sectional area. The theory represents the two-dimensional mid-span plane of a long rectangular channel and therefore neglects sidewall stresses. In the motivating SC-LAD application, the channel has an open exit at $x=L$ and a permeable screened upper wall, as illustrated in \cref{fig:schematic}; the lower wall is solid, and the upstream end at $x=0$ is closed. The upper and lower walls are located at $y=\pm H(x)/2$. A diverging configuration is represented equivalently by an area expansion in the positive $x$-direction. During continuous operation, fluid is driven across the porous interface by a pressure difference and transported longitudinally toward the open exit.

A defining geometric characteristic of such systems is their slenderness: the dimensional channel length is much larger than the outlet height, and the wall slope is small. With the present scaling, $L/H \gg 1$, longitudinal derivatives are smaller than transverse derivatives by $O(L^{-1})$, and $v/u=O(L^{-1})$. As shown by \citet{williams_viscous_1963}, the transverse pressure gradient is then asymptotically negligible, while longitudinal viscous diffusion is smaller than transverse diffusion by $O(L^{-2})$. The retained equations are therefore the leading slender-channel, or boundary-layer, equations for an internal geometry; entrance, exit, and sidewall corrections are not included. For the length used here, $L=20$, the neglected longitudinal diffusion is $O(L^{-2})\approx\num{2.5e-3}$ relative to the retained terms. Departures from the reduced equations are expected to be confined to regions of $O(1)$ length near the dead end and the exit, where longitudinal gradients are not small; how a developing profile approaches the similarity form in a porous channel depends on the wall Reynolds number and on the upstream condition~\citep{brady_flow_1984}.

Under these conditions, the two-dimensional, isothermal, laminar flow within the slender duct is governed by the steady conservation equations for mass and linear momentum in the longitudinal and transverse directions, respectively, expressed in dimensionless form as

\begin{subequations}
    \begin{gather}
        \frac{\partial u}{\partial x}
        + \frac{\partial v}{\partial y} = 0
        \label{eq:continuity}
        \\
        u \frac{\partial u}{\partial x}
        + v \frac{\partial u}{\partial y}
        = -\frac{\partial p}{\partial x}
        + \frac{1}{\Rey} \frac{\partial^2 u}{\partial y^2}
        \label{eq:mom_x}
        \\
        \frac{\partial p}{\partial y} = 0
        \label{eq:mom_y}
    \end{gather}
\end{subequations}
Here, $u = \hat{u}/\hat{U}_e$ and $v = \hat{v}/\hat{U}_e$ denote the dimensionless velocity components in the longitudinal and transverse directions, scaled by the mean exit velocity $\hat{U}_e$. The hat decoration ($\hat{\phantom{a}}$) indicates dimensional quantities. The static pressure $\hat{p}$ is non-dimensionalized by the dynamic pressure scale, $p = \hat{p}/(\hat{\rho}\hat{U}_e^2)$, where $\hat{\rho}$ is the fluid density. The independent spatial variables $x = \hat{x}/\hat{H}_e$ and $y= \hat{y}/\hat{H}_e$ are scaled by the full outlet height, $\hat{H}_e$. The global Reynolds number governing the flow is $\Rey = \hat{H}_e\hat{U}_e/ \hat{\nu}$, where $\hat{\nu}$ is the kinematic viscosity of the fluid. The analytical stress term contains molecular viscosity only.

The exit velocity is not imposed by the governing equations; it is selected here because, in SC-LAD operation, the outflow demanded by the downstream system is the specified design quantity. With this choice, $\hat U_e$ and $\Rey$ are inputs, and the reservoir pressure $P_0$ is part of the solution. When the pressure difference between the reservoir and the exit is specified instead, the corresponding $\Rey$ follows from inverting the monotonic relation between the maximum screen pressure difference and $\Rey$ (\cref{sec:scaling}), for example by a one-dimensional root search on $\Rey$ using the model. A pressure-based velocity scale, $(\Delta\hat P/\hat\rho)^{1/2}$ with $\Delta\hat P$ the reservoir-to-exit pressure difference, is an equivalent alternative that would make $\Rey$ an output; it is not adopted here to retain the classical exit-flow normalization of porous-channel theory.

To account for the non-parallel nature of the bounding walls, we apply a coordinate transformation that maps the variable-height domain to a rectangular theoretical domain

\begin{subequations}
    \begin{gather}
        \xi = x
        \\
        \eta = y/H(\xi)
    \end{gather}
    \label{eq:coordinates}
\end{subequations}
where $H(\xi)$ denotes the dimensionless local channel height -- scaled by $\hat{H}_e$ -- at the longitudinal position $\xi$. With a fixed outlet height $H(L) = H_e = 1$, symmetric linear taper, and total included angle $\varphi$ (positive for divergence),

\begin{equation}\label{eq:height}
    H(\xi)=1+2(\xi-L)\tan\left(\frac{\varphi}{2}\right)
    \qquad \text{and} \qquad
    \frac{dH}{d\xi} =2\tan\left(\frac{\varphi}{2}\right).
\end{equation}
Derivatives at fixed physical $y$ are transformed according to

\begin{equation}\label{eq:transformed_derivatives}
    \frac{\partial}{\partial x}
    =\frac{\partial}{\partial\xi}
    -\frac{\eta}{H} \frac{dH}{d\xi} \frac{\partial}{\partial\eta}
    \qquad \text{and} \qquad
    \frac{\partial}{\partial y}=\frac{1}{H}\frac{\partial}{\partial\eta}
\end{equation}
This mapping is used throughout the reduced models.

\subsection{Slender Duct Flow with Pressure-Dependent Wall Injection\label{sec:injection}}
We set the origin of the longitudinal coordinate, $\xi = 0$, at the upstream dead end of the porous section. The continuous addition of mass strongly influences the local kinematics of the flow field. To model this, the longitudinal velocity profile is assumed to take a separable form

\begin{equation}\label{eq:injection_components}
    u(\xi,\eta) = \frac{f(\xi)}{H(\xi)} g(\eta)
\end{equation}
where $f(\xi) = \int_{-H/2}^{H/2}{u dy}$ is the dimensionless cross-sectional flow rate and $g(\eta)$ prescribes the transverse longitudinal velocity profile -- assuming no-slip at the walls, $g(\pm 1/2) = 0$. The normalization $\int_{-1/2}^{1/2}g\,d\eta=1$ makes \cref{eq:injection_components} consistent with this definition of $f$. Only the amplitude $f/H$ varies longitudinally in this pressure-dependent, frozen-shape closure. A Poiseuille profile has historically been used as the small-injection approximation~\citep{hartwig_analytical_2014}; \cref{sec:uniform_injection} develops a taper- and injection-dependent profile for use as the fixed closure.

Substituting the separable longitudinal velocity profile into the continuity equation, \cref{eq:continuity}, and transforming the differential operators into the $(\xi, \eta)$ domain yield an explicit expression for the transverse velocity component

\begin{equation}\label{eq:injection_v}
    v =
    -\frac{df}{d\xi} \int_{-1/2}^{\eta} {g d\bar{\eta}}
    + \frac{f}{H} \frac{dH}{d\xi} \eta g
\end{equation}
For a constant-area duct ($H=1, dH/d\xi=0$), \cref{eq:injection_v} reduces to the straight-channel expression of \citet{darr_hydrodynamic_2017}. With $y$ positive upward, inward injection through the upper wall has a negative Cartesian transverse component. Defining $v_\inj(\xi)\equiv v(\xi,1/2)$ yields

\begin{equation}\label{eq:v_inj}
    v_\inj =
    -\frac{df}{d\xi} \int_{-1/2}^{1/2}{g d\eta}
    = - \frac{df}{d\xi}
\end{equation}
The true inward wall-normal speed differs from $-v_\inj$ by the factor $\{1+[(dH/d\xi)/2]^2\}^{-1/2}=1+O[(dH/d\xi)^2]$, beyond the retained slender-order accuracy.

The coupling between the internal channel flow and the external reservoir is governed by the hydraulic resistance of the porous wall. Building on the classical formulation of \citet{armour_fluid_1968}, the pressure drop across the permeable medium is expressed as a quadratic function of the local injection velocity~\citep{hartwig_analytical_2014}

\begin{equation}\label{eq:pressure}
    p(\xi) -
    P_0
    = - \Delta P_\fts =
    - \bigg[ \frac{C_D}{\Rey} |v_\inj(\xi)| + C_F v_\inj^2(\xi) \bigg]
\end{equation}
where $P_0$ is the constant hydrostatic pressure of the external reservoir, and $\Delta P_\fts$ denotes the localized pressure loss across the screen. The Darcy (viscous) and Forchheimer (inertial) resistance coefficients are respectively defined as~\citep{armour_fluid_1968}

\begin{subequations}
    \begin{gather}
        C_D =
        \bar{\alpha} \frac{\hat{q} \hat{b} \hat{a}^2}{\varepsilon^2} \hat{H}_e
        \\
        C_F =
        \bar{\beta} \frac{\hat{q} \hat{b}}{\varepsilon^2 \hat{D}_p}
    \end{gather}
\end{subequations}
Here, $\hat{q}$ is the screen tortuosity factor, $\hat{b}$ is the screen thickness, $\hat{a}$ is the surface-to-volume ratio, $\varepsilon$ is the void fraction, and $\hat{D}_p$ is the effective pore diameter. The parameters $\bar{\alpha}$ and $\bar{\beta}$ are empirical fitting coefficients specific to the screen weave. The linear term represents viscous (Darcy) resistance, whereas the quadratic term represents inertial (Forchheimer) resistance, which becomes significant at larger injection speeds~\citep{darr_flowthroughscreen_2019}. Both terms are retained at all Reynolds numbers considered.

To determine the longitudinal evolution of the flow, we employ the Kármán-Pohlhausen momentum integral technique. The governing integro-differential equation is derived by adding the longitudinal momentum equation, \cref{eq:mom_x}, to the continuity equation, \cref{eq:continuity}, multiplied by $u$, and integrating over the transverse domain

\begin{equation}\label{eq:momentum_integral}
    \int_{-H/2}^{H/2}{
        \left[
            \frac{\partial u^2}{\partial x}
            + \frac{\partial (uv)}{\partial y}
        \right] dy
    }
    = - \int_{-H/2}^{H/2}{
        \left[
            \frac{\partial p}{\partial x}
            + \frac{1}{\Rey} \frac{\partial^2 u}{\partial y^2}
        \right] dy
    }
\end{equation}
Substituting the transformed coordinates and velocity components into \cref{eq:momentum_integral}, and differentiating the screen relation \cref{eq:pressure} for the one-way injection branch $df/d\xi \geqslant 0$, yields a nonlinear, second-order ordinary differential equation for $f(\xi)$

\begin{equation}\label{eq:injection_ode}
    \bigg(
        \frac{C_D}{\Rey}
        + 2 C_F \frac{df}{d\xi}
    \bigg) H \frac{d^2 f}{d\xi^2}
    + I_2 \frac{f}{H} \left(
        \frac{f}{H} \frac{dH}{d\xi}
        - 2 \frac{df}{d\xi}
    \right)
    + \frac{S_g}{\Rey} \frac{f}{H^2}
    = 0
\end{equation}
where

\begin{equation*}
    I_2 = \int_{-1/2}^{1/2}{
        g^2 d\eta
    }
    \qquad \text{and} \qquad
    S_g = [g']_{-1/2}^{1/2}
\end{equation*}
with primes denoting derivatives with respect to $\eta$.

Because the dead end carries no longitudinal flow and $f$ is scaled by the exit flow, the boundary conditions are
\begin{equation}
    f(0) = f(L) - 1 = 0
\end{equation}
In the degenerate geometry of perfectly parallel walls, where $H = 1$ (i.e., $dH/d\xi = 0$) globally, \cref{eq:injection_ode} reduces to the structural form of the constant-area boundary value problem analyzed by \citet{darr_hydrodynamic_2017}.

\subsection{Slender Duct Flow with Uniform Wall Injection\label{sec:uniform_injection}}
The closure of the integral equation depends on the transverse shear profile $g(\eta)$. Classical impermeable-channel profiles provide the zero-injection limit, but at finite injection they do not capture the skewness induced by transverse momentum entering through the upper wall. A profile that also responds to wall taper is therefore sought.

Although \citet{darr_hydrodynamic_2017} demonstrated that $f(\xi)$ is weakly sensitive to minor profile variations at low injection rates, their empirically fitted straight-channel profile is not necessarily transferable to a converging or diverging duct. We therefore construct a frozen-coefficient local-similarity approximation that combines the porous-channel framework of \citet{berman_laminar_1953} with the slenderness formulation of \citet{williams_viscous_1963}.

We define a stream function $\psi$ that satisfies continuity and allows the transverse function to depend parametrically on longitudinal position,

\begin{equation}\label{eq:local_streamfunction}
    \psi(\xi, \eta) = Q(\xi) F(\eta;\xi)
\end{equation}
where $Q(\xi) = Q_0 + v_w \xi$ is the dimensionless cumulative wall injection flow rate based on the prescribed upstream flow $Q_0$ (at $\xi=0$), and the locally uniform average injection velocity $v_w$. Here $Q_0 = 0$ for the dead-ended injection problem. The function $F(\eta;\xi)$ is the normalized stream function: the separable form \cref{eq:local_streamfunction} splits $\psi$ into the cumulative flow-rate amplitude $Q(\xi)$ and a transverse shape $F$, with $F(-1/2)=0$ on the solid wall and $F(1/2)=1$ on the porous wall, so that $Q$ is the volume flux carried between them.

The linear form of $Q(\xi)$ corresponds to uniform injection and is used only to construct the transverse profile. As shown in the pressure-driven calculations (\cref{sec:results}), it is a good approximation at low Reynolds number but mostly qualitative at high Reynolds number.
The pressure-dependent model does not assume uniform injection for $f(\xi)$; this non-uniformity affects only the shape used for the closure, and its consequences are assessed through the comparisons in \cref{sec:results} and \cref{app:errors}.

Taking the longitudinal derivative at fixed physical position $y$ gives the exact kinematic relations

\begin{subequations}\label{eq:exact_local_velocities}
    \begin{gather}
        u = \frac{Q}{H} F'\\
        v = -v_wF - Q \frac{\partial F}{\partial \xi} + \frac{Q}{H} \frac{dH}{d\xi} \eta F'
    \end{gather}
\end{subequations}
The frozen-coefficient local-similarity approximation sets $\partial F/\partial \xi=0$ while solving at a given longitudinal position. The velocities used in the local problem are therefore

\begin{subequations}\label{eq:local_velocities}
\begin{gather}
    u = \frac{Q}{H}F'\\
    v = -v_wF + \frac{Q}{H} \frac{dH}{d\xi}\eta F'
\end{gather}
\end{subequations}
Substituting the frozen-coefficient velocities \cref{eq:local_velocities} into the leading longitudinal momentum equation, \cref{eq:mom_x}, gives the third-order local problem

\begin{equation}\label{eq:uniform_injection_ode}
    F'''
    + \Rey_w  \left(
        F F'' - F'^2
    \right)
    + B Q F'^2
    = - \Lambda
\end{equation}
Here $\Rey_w=v_w\Rey H$, $B=\Rey (dH/d\xi)$, and $\Lambda=\alpha/Q$ is the scaled pressure gradient. Because the pressure gradient is independent of $\eta$, $\Lambda$ is an unknown constant: the third-order equation is subject to the four boundary conditions given below, and the additional condition determines $\Lambda$ together with $F$. It is therefore a nonlinear eigenvalue of the boundary-value problem. If the longitudinal dependence of $F$ in \cref{eq:local_streamfunction} is retained, the left-hand side of \cref{eq:uniform_injection_ode} contains the additional term

\begin{equation}\label{eq:nonsimilarity_term}
    \mathcal N = -\Rey Q H \left(
        \frac{\partial^2 F}{\partial \xi \partial \eta} F' - \frac{\partial F}{\partial \xi} F''
    \right).
\end{equation}
Thus \cref{eq:uniform_injection_ode} is obtained by setting $\mathcal N = 0$ and freezing $\Rey_w$, $BQ$, and $\Lambda$ at each longitudinal position. It is exact in the global limits identified below, but it is a local approximation when taper and injection act simultaneously. For the dead-ended case, the equation is applied for $Q>0$, and the state at $\xi=0$ is understood as the limit $Q\to0^+$.

Assuming an asymmetric configuration comprising a solid bottom wall ($\eta=-1/2$) and a purely porous top wall ($\eta=1/2$), the boundary conditions enforcing no-slip and matching mass injection are

\begin{equation}
        F \big( -\tfrac{1}{2} \big)
        = F' \big(-\tfrac{1}{2} \big)
        = F \big( \tfrac{1}{2} \big) - 1
        = F' \big( \tfrac{1}{2} \big)
        = 0
\end{equation}
The consistency of \cref{eq:uniform_injection_ode} is illustrated by two global limits for which $\partial F/\partial \xi =0$:

\begin{itemize}
    \item \textbf{Berman Flow (Porous Channel):}
    For parallel walls, $dH/d\xi = 0$ and the geometric parameter $B$ vanishes. \Cref{eq:uniform_injection_ode} reduces to the semiporous Berman equation
    
    \begin{equation}
        F''' + \Rey_w (F F'' - F'^2) = - \Lambda
    \end{equation}
    \item \textbf{Jeffery-Hamel Flow (Slender Wedge):}
    In the absence of wall injection, $v_w = 0$ and $\Rey_w = 0$. With the through-flow normalization $Q=1$, the problem reduces to the impermeable slender-wedge equation
    
    \begin{equation}\label{eq:slender_ode}
        F''' + B F'^2 = - \alpha
    \end{equation}
\end{itemize}
In the limiting case of straight, impermeable walls ($B = 0, Re_w = 0$), \cref{eq:slender_ode} yields the exact analytical Poiseuille parabolic profile $F'_0 = \alpha(1/4 - \eta^2) / 2$ with eigenvalue $\alpha = 12$.

By defining the transverse shear profile as the derivative of this generalized similarity function,

\begin{equation}
    g(\eta) = F'(\eta)
\end{equation}
we obtain the profile used to close the Kármán-Pohlhausen equation. For the dead-ended uniform-injection normalization, $Q(L)=v_wL=1$, so $v_w=1/L$; at the outlet $H(L)=1$ and $\Rey_w(L)=v_w\Rey=\Rey/L$. Solving \cref{eq:uniform_injection_ode} at that location yields a profile that contains both taper and injection effects at the outlet. This profile is then held fixed in \cref{eq:injection_ode} to determine $f(\xi)$ and the pressure distribution. Accordingly, the pressure-dependent model uses an outlet-based frozen-shape closure rather than a dynamically evolving transverse profile.

The outlet is selected for several reasons. First, it is the only position where the normalization is fixed independently of the solution ($H=1$, $Q=1$), so the closure does not depend on an intermediate, solution-dependent station. Moreover, the momentum flux and the wall Reynolds number are largest there, so the outlet profile carries the strongest combined effect of injection and taper. Lastly, in the cases studied, the maximum screen pressure difference, which controls the capillary margin, occurs at the outlet (\cref{sec:pressure_dependent}). A profile frozen at another station (e.g. $\xi=L/2$) is equally admissible within the approximation; it would weight the upstream region more heavily at the expense of the outlet. Freezing the profile keeps $I_2$ and $S_g$ in \cref{eq:injection_ode} constant, so the pressure-dependent problem remains a two-point boundary-value problem for an ordinary differential equation. Allowing $g$ to evolve with $\xi$ would retain the non-similarity term \cref{eq:nonsimilarity_term} and couple it to the unknown injection distribution, turning the problem into a parabolic system of partial differential equations to be marched in $\xi$ and iterated with the screen law, which is beyond the scope of the present reduced model.

\section{Numerical Formulation\label{sec:numerical}}
To assess the local-similarity and Kármán-Pohlhausen approximations, computational fluid dynamics (CFD) simulations are performed. The numerical framework captures the coupled interaction between internal channel hydrodynamics and transverse mass injection across the permeable boundary. The commercial finite-volume software ANSYS\textsuperscript{\textregistered} Fluent 2024 R1 is used to integrate the two-dimensional governing equations of motion.

Two distinct numerical evaluations are performed. The first addresses a slender channel with uniformly prescribed injection and tests the frozen-coefficient local-similarity approximation in the laminar calculations. To separate the error of this approximation from that of turbulence modeling, the uniform-injection cases are also computed with the laminar equations at $\Rey=10^4$ and $10^5$. These laminar high-Reynolds-number solutions are not intended to represent the physical flow, which would be turbulent; they share the stress model of the analytical problem and therefore isolate the local-similarity error (\cref{app:laminar}). The second evaluates the pressure-dependent injection model relevant to SC-LAD operation. Because this analytical model also uses a fixed outlet profile in the momentum integral, the comparison spans $\Rey=\num{e3}$ to \num{e5}; the \num{e4} and \num{e5} numerical cases use Reynolds-averaged Navier-Stokes (RANS) and are interpreted as mean-flow comparisons rather than validation of the laminar analytical stress model.

\subsection{Computational Domain and Discretization}
The two-dimensional computational domain represents the mid-span plane of the physical channel. The reference length scale is the full channel height at the exit, $\hat H_e=\SI{25.4}{\milli\meter}$. The dimensionless length is $L=20$, corresponding to $\hat L=\SI{508}{\milli\meter}$; the tested slopes are small but finite.

The permeable boundary is modeled as a homogeneous volumetric porous zone of finite thickness $\hat b=\SI{0.1524}{\milli\meter}$ rather than as an infinitesimal porous jump. The thickness and resistance parameters represent a $200\times1400$ Dutch Twill weave screen~\citep{darr_flowthroughscreen_2019}; individual wires and weave anisotropy are not resolved. The fluid and porous regions share a conformal interface. Diverging and converging configurations retain the fixed exit height $\hat H_e$ and use the linear taper in \cref{eq:height}, with total included angles from \SI{-2}{\degree} to \SI{2}{\degree}.

Spatial discretization is achieved using a structured, body-fitted quadrilateral mesh. Resolving the velocity gradients induced by transverse mass addition, particularly at high Reynolds numbers, requires near-wall refinement. The grid is discretized with \num{4064} uniform divisions in the longitudinal direction. The transverse coordinate uses 200 divisions across the fluid channel and 16 divisions across the microscopic thickness of the porous zone. A transverse bias factor is applied to smoothly transition the grid spacing from the solid and porous boundaries toward the channel core. The first-cell height adjacent to the walls is maintained at \SI{9.53}{\micro\meter}.

A mesh-sensitivity study was conducted for straight, converging, and diverging channels at $\Rey=10^5$, the case with the most stringent near-wall resolution requirement, using four grids with between $5.6\times10^4$ and $1.98\times10^6$ nodes. Three quantities were monitored: the exit velocity profile, the centerline pressure distribution, and the transverse injection velocity along the porous wall. The exit velocity profile and the centerline pressure were insensitive to the grid. The transverse injection velocity was the most grid-sensitive reported quantity, and the layer adjacent to the porous interface of the tapered channels was the hardest region to resolve: the coarser grids overpredicted the injection velocity in the converging channel and produced a step-like artifact near the porous interface in the diverging channel, and both effects vanish with refinement. The selected mesh, comprising approximately $8.82\times10^5$ nodes, yielded a wall-averaged $y^+$ between 0.52 and 0.80 in the RANS cases, so that the viscous sublayer is resolved by the SST model rather than bridged by wall functions, and an injection-velocity RMSE of at most $7\times10^{-4}$ relative to the fine mesh under the normalization used in the study. This mesh was used for the reported calculations; the full grid sequence is documented by \citet{millett_theoretical_2026}.

\subsection{Flow Regimes and Turbulence Modeling}
The modeling of the fluid stresses depends on the local flow regime, parameterized by the exit Reynolds number. Liquid oxygen (LOX) at a cryogenic stagnation temperature of \SI{90}{\kelvin} is used as the working fluid, with a constant density of $\hat{\rho} = \SI{1142}{\kilogram\per\cubic\meter}$ and a dynamic viscosity of $\hat{\mu} = \SI{1.9582e-4}{\kilogram\per\meter\per\second}$.
The $\Rey=1000$ cases in both numerical assessments, together with the uniform-injection cases at $\Rey=2000$, $10^4$, and $10^5$, are solved with the laminar Navier-Stokes equations and no turbulence closure. For the $\Rey=10^4$ and $10^5$ pressure-dependent cases, the two-equation Shear Stress Transport (SST) $k$--$\omega$ RANS model is employed as an engineering mean-flow closure for the favorable- and adverse-pressure-gradient configurations. No transition model is used, so these calculations do not identify a physical transition Reynolds number. Injection-driven duct flows are known to undergo transition and to develop turbulence structures that differ from those of impermeable channels~\citep{beddini_injectioninduced_1986,apte_largeeddy_2003}; the RANS results are therefore used as engineering mean-flow estimates rather than as a reference for the turbulent stresses. The model blends $k$--$\omega$ behavior near walls with $k$--$\epsilon$ behavior away from them. The retained constants are $\alpha_\infty^*=1.0$, $\alpha_\infty=0.52$, $\beta_\infty^*=0.09$, $a_1=0.31$, $\beta_{i,\mathrm{inner}}=0.075$, and $\beta_{i,\mathrm{outer}}=0.0828$. The TKE Prandtl numbers are \num{1.176} and \num{1.0}, the specific-dissipation-rate Prandtl numbers are \num{2.0} and \num{1.168}, the turbulent and wall energy Prandtl numbers are \num{0.85}, and the production-limiter factor is \num{10}.

\subsection{Boundary Conditions and Numerical Solution Procedure}
The coupling between the external fluid reservoir and the internal channel flow is governed by the Darcy-Forchheimer formulation in the volumetric porous zone. The resistance tensor is characterized by semi-empirical coefficients derived by \citet{armour_fluid_1968}. Based on the physical screen parameters, the isotropic viscous resistance coefficient is set to $\SI{3.797e11}{\per\square\meter}$, the inertial resistance coefficient to $\SI{8.455e5}{\per\meter}$, and the macroscopic void fraction to $\varepsilon = 0.248$.

For the pressure-dependent cases, a pressure inlet is applied to the exterior face of the porous zone, and a pressure outlet ($\hat p_\mathrm{gauge}=\SI{0}{\pascal}$) is imposed at the channel exit. Inlet turbulence quantities are set to the solver defaults, a turbulence intensity of \SI{5}{\percent} and a turbulent viscosity ratio of 10. The exterior pressure that yields the target exit Reynolds number is found iteratively: (i)~a preliminary calculation with a mass-flow inlet sized for the target exit Reynolds number provides an initial estimate of the required exterior pressure, taken as the area-weighted average static pressure on the exterior face; (ii)~this pressure is imposed in a pressure-driven calculation, in which the wall-flux distribution develops from the coupled solution; (iii)~the resulting exit Reynolds number is compared with the target, and the exterior pressure is corrected manually; steps (ii)--(iii) are repeated until the exit Reynolds number matches the target within a \SI{0.1}{\percent} absolute tolerance. The dead end and all solid surfaces are no-slip, impermeable boundaries. No-slip is not imposed at the interface between the channel and the porous zone, where the tangential velocity results from the momentum balance with the Darcy-Forchheimer sink, whereas the analytical model assumes $g(1/2)=0$. In the computed cases the tangential velocity at this interface is at most \SI{0.1}{\percent} of the maximum longitudinal velocity of the same section, so the two descriptions are effectively equivalent. For the uniform-injection cases, the upper wall is assigned the prescribed inward normal speed $v_w=1/L$, and the open end remains a pressure outlet.

The pressure-velocity coupling uses the fully implicit, pressure-based Coupled algorithm of Fluent, with Rhie-Chow interpolation of the face mass fluxes, and the steady solution is approached with the pseudo-transient formulation and a global pseudo-time step. Spatial gradients are reconstructed using a least-squares, cell-based method. Momentum, turbulent kinetic energy, and specific dissipation rate are treated with second-order upwinding, and pressure uses the standard second-order interpolation scheme of Fluent. Iterations continue until the reported absolute residuals for all solved conservation equations fall below \num{e-6}.

\begin{figure}
    \centering
    \begin{subfigure}[t]{0.47\textwidth}
         \includegraphics{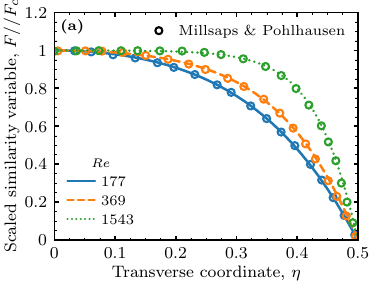}
    \end{subfigure}
    \begin{subfigure}[t]{0.4\textwidth}
         \includegraphics{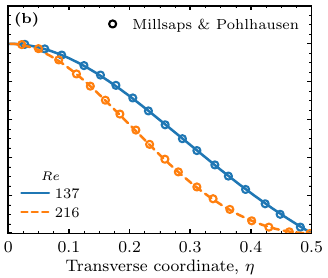}
    \end{subfigure}
    \caption{Scaled similarity variable, $F/F_c$, comparison between the present model (lines) and \citet{millsaps_thermal_1953} (symbols) for selected $\Rey$ for (a)~converging and (b)~diverging channels.}
    \label{fig:pohlhausen}
\end{figure}

\section{Validation\label{sec:validation}}
Before investigating the coupled parameter space, the formulation is tested under a series of consistency, verification, and validation steps. Since the model combines transverse injection, geometric area change, an integral closure, and an empirical screen law, each effect is initially tested independently. Recovery of limiting equations verifies the algebra, comparisons with full numerical solutions assess the reduced approximations, and measurements are used to test the combined straight-channel model.

The sequence begins by suppressing injection and comparing the impermeable slender-wedge limit to a traditional wedge-flow solution. It then sets $dH/d\xi=0$ and compares the pressure-dependent straight-channel model against published measurements. A code-to-code benchmark then assesses the finite porous-zone implementation relative to published SC-LAD computations, complementing the mesh-sensitivity study of \cref{sec:numerical}, which establishes that the numerical solutions are not limited by discretization. The coupled cases, in which taper and injection act simultaneously, are compared directly with the present two-dimensional calculations in \cref{sec:results}.

The scope of these comparisons is as follows. The limiting cases verify the reduced equations; the straight-channel measurements validate the combined model (profile closure, momentum integral, and screen law) without taper; and the two-dimensional calculations assess the reduced approximations, laminar for uniform injection and RANS for the pressure-dependent cases at $\Rey=10^4$ and $10^5$. No independent measurements are available for tapered channels with injection, so the tapered results are assessed against the numerical solutions only. Quantitative error measures for all comparisons are given in \cref{app:errors}.

\begin{figure}
    \centering
    \begin{subfigure}[t]{0.46\textwidth}
        \includegraphics{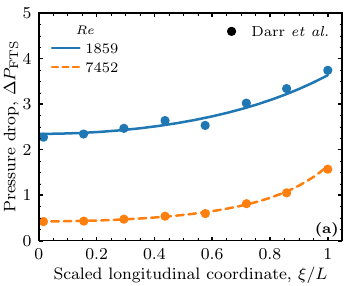}
    \end{subfigure}
    \hspace{0em}
    \begin{subfigure}[t]{0.48\textwidth}
        \includegraphics{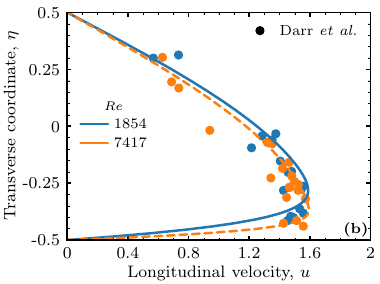}
    \end{subfigure}
    \caption{Comparison between the present model (lines) and experimental data \citep{darr_hydrodynamic_2017} (symbols) for selected Reynolds numbers. (a)~pressure; (b)~longitudinal velocity.}
    \label{fig:darr}
\end{figure}

\subsection{Asymptotic Limits of the Similarity Framework}
To isolate the geometric scaling parameter $B$ from the effects of mass injection, we first consider the limiting case of a slender channel bounded by solid, impermeable walls. In this theoretical limit, the transverse injection velocity vanishes ($v_w = 0$), the wall Reynolds number approaches zero ($Re_w = 0$), and the cumulative longitudinal mass flux remains globally constant ($Q = 1$). Under these constraints, the generalized similarity equation, \cref{eq:uniform_injection_ode}, reduces exactly to the slender-channel approximation of the classic Jeffery-Hamel flow, \cref{eq:slender_ode}.

The analytical solutions for this impermeable limit are compared with the exact solutions derived by \citet{millsaps_thermal_1953} for viscous flows in wedge-shaped domains. To maintain consistency with their classical presentation, the similarity variable is evaluated using its derivative, which represents the normalized transverse velocity profile, and is scaled by the centerline maximum. The comparison is presented in \cref{fig:pohlhausen} for both converging and diverging geometries at a total wall angle of $|\varphi| = \SI{5}{\degree}$ for selected Reynolds numbers.

The normalized slender-channel profiles closely match the classical wedge-flow curves across the examined cases. Convergence produces a favorable pressure-gradient deformation and a flatter core as Reynolds number increases, whereas divergence produces an adverse-gradient deformation and a growing near-wall momentum deficit. Because the profiles are normalized by their centerline values and the classical geometry is radial rather than Cartesian, this comparison confirms the sign and profile deformation represented by $B$.

After checking the geometric limit, we then isolate wall injection within a straight, permeable channel. In this case, $B=0$ while $\Rey_w>0$. The comparison assesses the combined effectiveness of the corrected Kármán-Pohlhausen balance, the selected semiporous profile, and the empirical screen law.

The analytical predictions are compared to the distilled-water measurements from 
\citet{darr_hydrodynamic_2017} for a parallel liquid acquisition device equipped with a $200\times600$ Dutch Twill screen. \Cref{fig:darr}a shows the dimensionless flow-through-screen pressure difference, $\Delta P_\fts$, as a function of $\xi/L$. The model effectively captures the downstream pressure steepening and the pressure drop. This experimental screen differs from the $200\times1400$ screen used in the primary numerical cases.

\Cref{fig:darr}b compares the longitudinal velocity profile at the measurement station. Injection from the upper boundary displaces the velocity maximum toward the solid lower wall relative to the symmetric Poiseuille limit. The local-similarity profile captures the direction and approximate magnitude of this skewness without fitting a new polynomial. This supports applying a physics-based velocity-shape closure for the straight-channel regime tested.

\begin{figure}
    \centering
    \includegraphics{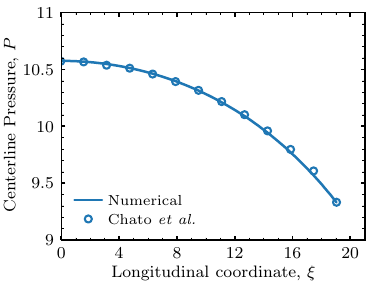}
    \caption{Centerline pressure drop comparison between the present numerical simulations (lines) and \citet{chato_cfd_2009} (symbols) for straight channels with $\Rey = \num{23967}$.}
    \label{fig:chato_pressure}
\end{figure}

\subsection{Computational Benchmark of the Porous Boundary}
To evaluate the volumetric porous-resistance implementation and pressure-velocity coupling, the numerical setup is compared against three-dimensional computational results from 
\citet{mcquillen_porous_2012,chato_cfd_2009}. The reference calculation considers liquid oxygen (LOX) at cryogenic conditions in a parallel-wall SC-LAD equipped with a $200\times1400$ Dutch Twill screen at a Reynolds number of $\Rey=\num{23967}$.

The current finite-volume model was executed using the same geometric scale, fluid properties, and Darcy-Forchheimer resistance coefficients, with pressure-driven boundary conditions. \Cref{fig:chato_pressure} shows the comparison of the static pressure drop along the longitudinal axis.

This calculation replicates the monotonic centerline-pressure decrease and matches the overall magnitude of the published curve. The differences near the exit can arise from several sources: the different turbulence models; the two-dimensional mid-span representation versus the three-dimensional reference geometry, including sidewall friction; the representation of the screen as a volumetric porous zone rather than a porous jump; differences in the outlet boundary condition and in the treatment of the exit region; mesh resolution; and the digitization of the published curve. Since both datasets are computational, this is a code-to-code benchmark of the pressure-driven porous-zone implementation.

\begin{figure}
    \centering
    \begin{subfigure}[t]{0.48\textwidth}
        \includegraphics{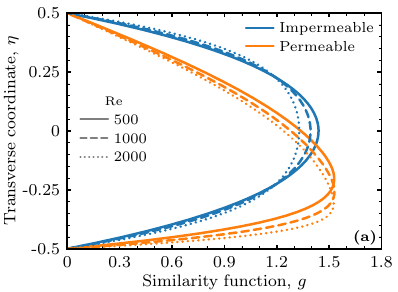}
    \end{subfigure}
    \hspace{0.5em}
    \begin{subfigure}[t]{0.44\textwidth}
         \includegraphics{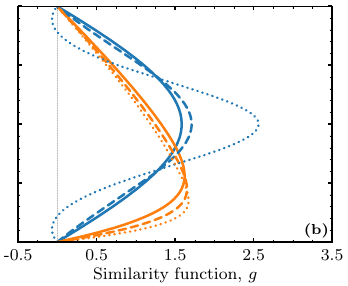}
    \end{subfigure}
    \caption{Effect of $\Rey$ on similarity solutions of slender permeable and impermeable (a)~converging and (b)~diverging channels with $|\varphi| = \SI{0.6}{\degree}$. Channel length $L = 20$. Negative $g$ in (b) indicates local reverse flow in the impermeable solution.}
    \label{fig:Re_comparison}
\end{figure}
\begin{figure}
    \centering
    \begin{subfigure}[t]{0.48\textwidth}
         \includegraphics{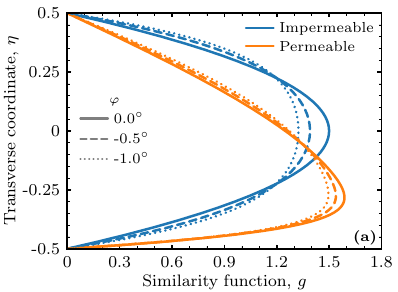}
    \end{subfigure}
    \hspace{0.5em}
    \begin{subfigure}[t]{0.44\textwidth}
         \includegraphics{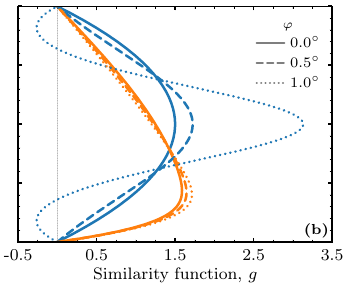}
    \end{subfigure}
    \caption{Effect of $\varphi$ on similarity solutions of slender permeable and impermeable (a)~converging and (b)~diverging channels with $\Rey = \num{1250}$. Channel length $L = 20$. Negative $g$ in (b) indicates local reverse flow in the impermeable solution, which is suppressed by injection in the permeable solution.}
    \label{fig:angle_comparison}
\end{figure}

\section{Results\label{sec:results}}
We start with the longitudinal profiles obtained from the impermeable equation, \cref{eq:slender_ode}, and the uniformly permeable local equation, \cref{eq:uniform_injection_ode}. These slowly varying flows depend on the pressure-gradient eigenvalue ($\alpha$ or $\Lambda$, \cref{sec:uniform_injection}) and on $B=\Rey H'$, with $\Rey_w$ and $Q$ appearing in the permeable problem. With the convention in \cref{eq:height}, $B>0$ denotes divergence and $B<0$ convergence. The pressure-gradient eigenvalue is determined by the boundary-value problem rather than assigned solely by the sign of $B$.

\begin{figure}
    \centering
    \includegraphics{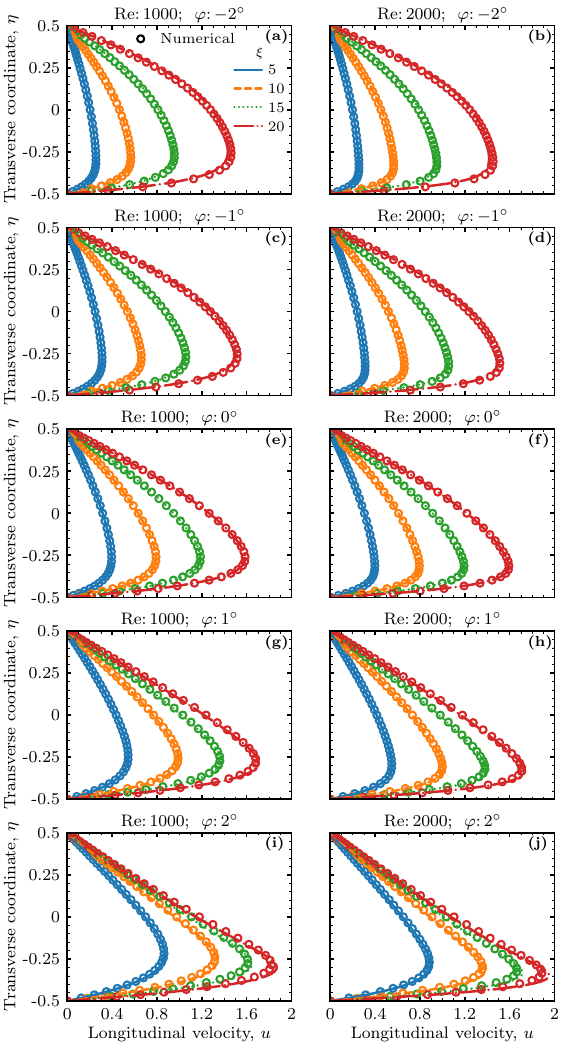}
    \caption{Longitudinal velocity comparison between the uniform wall injection-based model (lines) and numerical simulations (symbols) with (a)-(b)~$\varphi=\SI{-2}{\degree}$ (first row), (c)-(d)~$\varphi=\SI{-1}{\degree}$ (second row), (e)-(f)~$\varphi=\SI{0}{\degree}$ (third row), (g)-(h)~$\varphi=\SI{1}{\degree}$ (fourth row), (i)-(j)~$\varphi=\SI{2}{\degree}$ (fifth row). (a), (c), (e), (g), and (i)~$\Rey = \num{1000}$ (first column); (b), (d), (f), (h), and (j)~$\Rey = \num{2000}$ (second column). Permeable channel length $L = 20$.}
    \label{fig:meanbased_velocity_u}
\end{figure}
\begin{figure}
    \centering
    \includegraphics{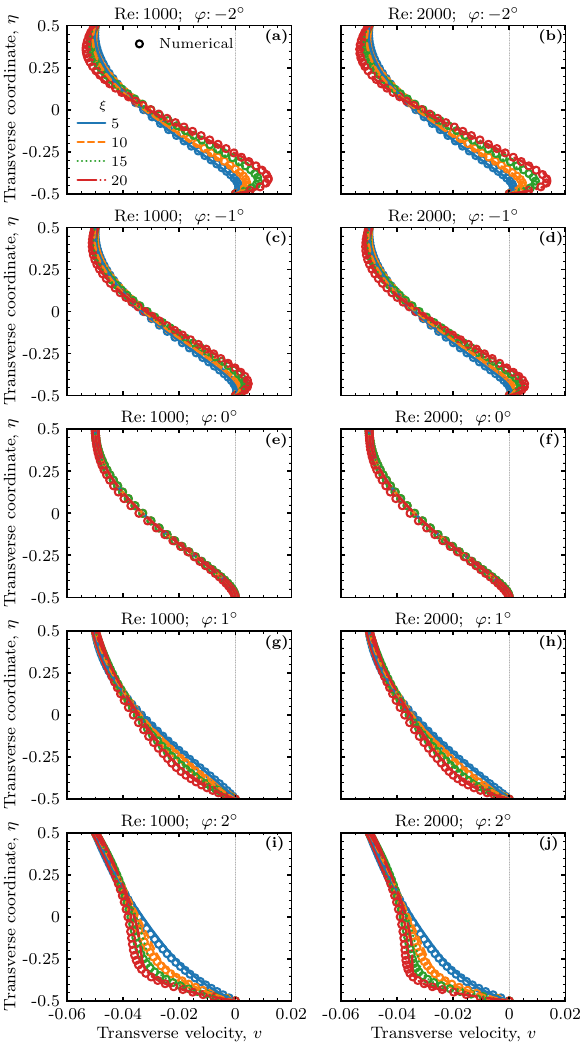}
    \caption{Transverse velocity comparison between the uniform wall injection-based model (lines) and numerical simulations (symbols) with (a)-(b)~$\varphi=\SI{-2}{\degree}$ (first row), (c)-(d)~$\varphi=\SI{-1}{\degree}$ (second row), (e)-(f)~$\varphi=\SI{0}{\degree}$ (third row), (g)-(h)~$\varphi=\SI{1}{\degree}$ (fourth row), (i)-(j)~$\varphi=\SI{2}{\degree}$ (fifth row). (a), (c), (e), (g), and (i)~$\Rey = \num{1000}$ (first column); (b), (d), (f), (h), and (j)~$\Rey = \num{2000}$ (second column). Permeable channel length $L = 20$.}
    \label{fig:meanbased_velocity_v}
\end{figure}

\Cref{fig:Re_comparison} shows the effect of the exit Reynolds number at a fixed total included angle of $|\varphi|=\SI{0.6}{\degree}$ for $\Rey=\numrange{500}{2000}$. In convergence, decreasing $B$ (i.e. increasing $|B|$ with $B<0$) flattens the central part of $g(\eta)$ and confines strong shear near the walls. Conversely, in divergence, increasing $B$ lowers the near-wall velocity relative to the core: the velocity gradient at the walls, and hence the wall shear, decreases while the centerline velocity increases to carry the same flow rate. The negative $g$ observed in the reduced impermeable solution indicates local reverse longitudinal flow on the computed branch; identifying physical separation would also require applying a wall-shear criterion and performing a stability analysis.

The geometric sensitivity is further examined by fixing $\Rey=\num{1250}$ and varying $\varphi$ in \cref{fig:angle_comparison}. Because slope and Reynolds number influence $B=\Rey H'$, increasing either produces related profile deformations when other parameters are held fixed. A more pronounced contraction produces a flatter core, whereas a greater expansion deepens the near-wall momentum deficit. The curves shown depict profile deformation along the selected numerical branch\footnote{Identification of bifurcation points and branch-stability was performed by \citet{daniels_high_1979}.}.

\begin{figure}
    \centering
    \includegraphics{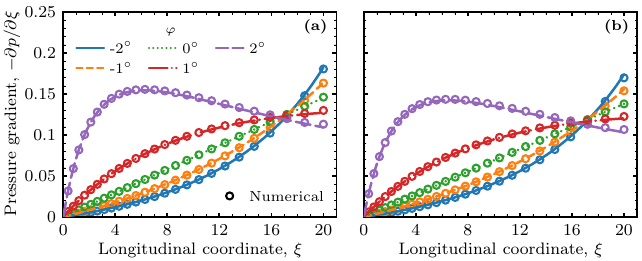}
    \caption{Pressure gradient comparison between the uniform wall injection-based model (lines) and numerical simulations (symbols) for converging ($\varphi=\SI{-2}{\degree}$ and \SI{-1}{\degree}), straight, and diverging ($\varphi=\SI{1}{\degree}$ and \SI{2}{\degree}) channels with Reynolds numbers (a)~\num{1000} and (b)~\num{2000}. Permeable channel length $L = 20$.}
    \label{fig:meanbased_pressure}
\end{figure}

For permeable walls, injection from the upper boundary disrupts the profile symmetry seen in \cref{fig:Re_comparison,fig:angle_comparison}. On the diverging branch, the added transverse momentum reduces the reverse-flow region predicted by the impermeable model. Conversely, in convergence, it pushes the strong shear toward the solid lower wall. The wall shear changes accordingly. For the outlet profiles in \cref{fig:Re_comparison,fig:angle_comparison}, the scaled shear at the solid wall, $g'(-1/2)$, is 14.2--26.4 for the permeable solutions, compared with 3.6--8.9 for the impermeable ones without reverse flow (6 for Poiseuille flow), whereas at the porous wall $|g'(1/2)|$ decreases to 2.5--3.4. The permeable wall shear is nearly insensitive to $\varphi$ at fixed $\Rey$, being controlled mainly by $\Rey_w$, and it remains positive in the diverging cases in which the impermeable solution has reverse flow ($g'(-1/2)<0$ for $\varphi=\SI{0.6}{\degree}$, $\Rey=2000$ and $\varphi=\SI{1}{\degree}$, $\Rey=1250$). These findings are specific to the parameter values shown and do not define a universal boundary.

This behavior reveals a limitation of using a straight, impermeable profile in a tapered SC-LAD momentum integral. Earlier models were developed primarily for constant-area channels~\citep{hartwig_analytical_2014,darr_hydrodynamic_2017}; \citet{millett_theoretical_2025} extended the method to non-parallel channels by employing a stretched Poiseuille profile. The present outlet closure includes both transverse injection and taper in the local profile equation. Across the cases examined below, this reduces the reverse-flow tendency caused when an impermeable profile is applied to a permeable, diverging duct. The numerical comparisons support the local closure of \cref{eq:uniform_injection_ode}.

\begin{figure}
    \centering
    \includegraphics{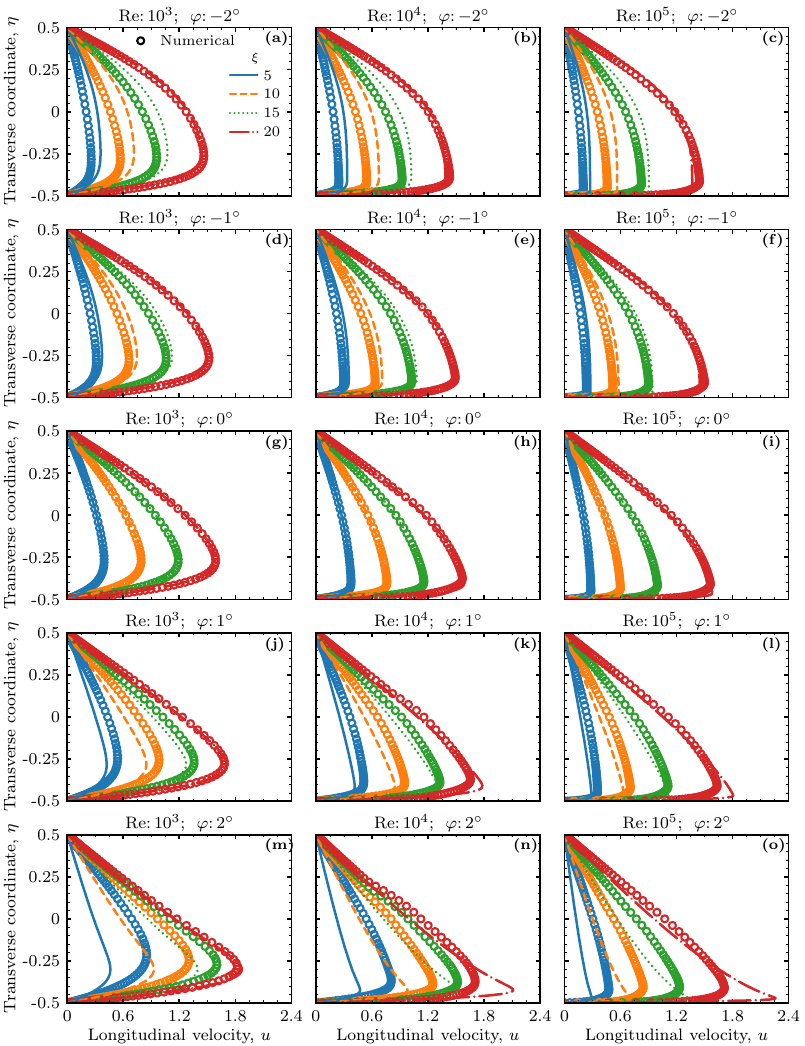}
    \caption{Longitudinal velocity comparison between the pressure-based wall injection model (lines) and numerical simulations (symbols) with (a)-(c)~$\varphi=\SI{-2}{\degree}$ (first row), (d)-(f)~$\varphi=\SI{-1}{\degree}$ (second row), (g)-(i)~$\varphi=\SI{0}{\degree}$ (third row), (j)-(l)~$\varphi=\SI{1}{\degree}$ (fourth row), (m)-(o)~$\varphi=\SI{2}{\degree}$ (fifth row). (a), (d), (g), (j), and (m)~$\Rey = \num{e3}$ (first column); (b), (e), (h), (k), and (n)~$\Rey = \num{e4}$ (second column); (c), (f), (i), (l), and (o)~$\Rey = \num{e5}$ (third column). Permeable channel length $L = 20$.}
    \label{fig:Pbased_velocity_u}
\end{figure}
\begin{figure}
    \centering
    \includegraphics{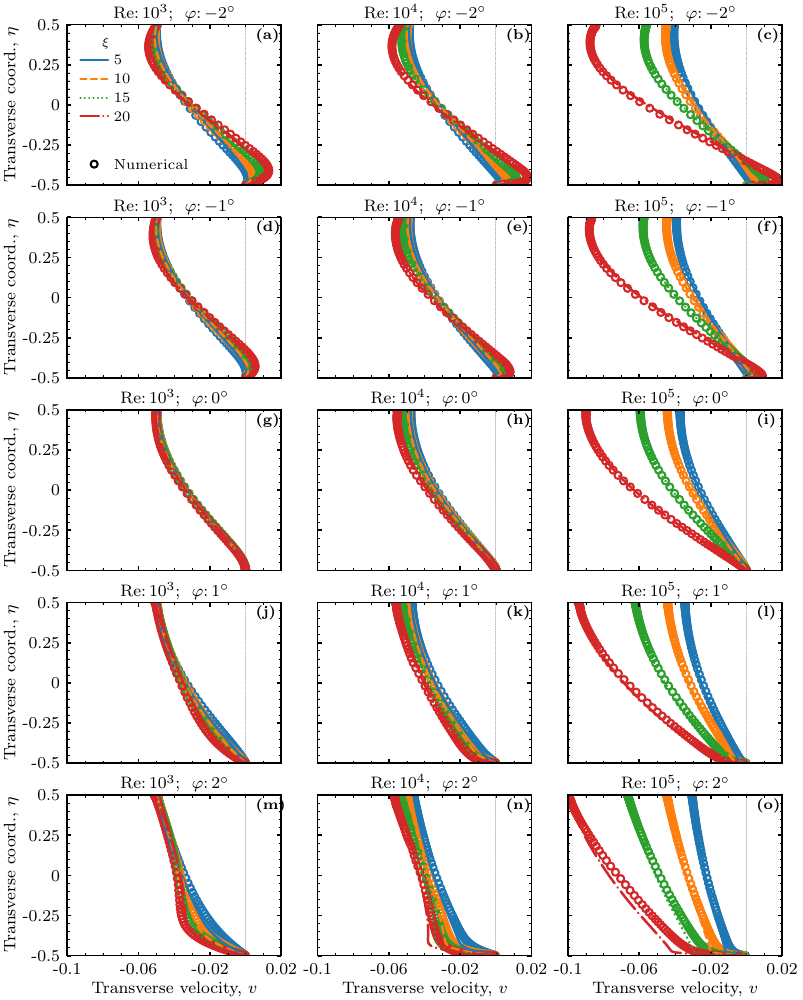}
    \caption{Transverse velocity comparison between the pressure-based wall injection model (lines) and numerical simulations (symbols) with (a)-(c)~$\varphi=\SI{-2}{\degree}$ (first row), (d)-(f)~$\varphi=\SI{-1}{\degree}$ (second row), (g)-(i)~$\varphi=\SI{0}{\degree}$ (third row), (j)-(l)~$\varphi=\SI{1}{\degree}$ (fourth row), (m)-(o)~$\varphi=\SI{2}{\degree}$ (fifth row). (a), (d), (g), (j), and (m)~$\Rey = \num{e3}$ (first column); (b), (e), (h), (k), and (n)~$\Rey = \num{e4}$ (second column); (c), (f), (i), (l), and (o)~$\Rey = \num{e5}$ (third column). Permeable channel length $L = 20$.}
    \label{fig:Pbased_velocity_v}
\end{figure}

\subsection{Slender Flows with Uniform Wall Injection}
Before applying the pressure-dependent closure, the frozen-coefficient local-similarity model for uniform wall injection, \cref{eq:uniform_injection_ode}, is evaluated. This comparison isolates the neglected non-similarity term in \cref{eq:nonsimilarity_term} without introducing the screen law or momentum-integral approximation. The CFD comparisons consider laminar flow at exit Reynolds numbers $\Rey=\num{1000}$ and \num{2000}; laminar solutions at $\Rey=10^4$ and $10^5$, which isolate the local-similarity error at higher wall Reynolds numbers, are reported in \cref{app:laminar}.

\Cref{fig:meanbased_velocity_u} compares the numerical profiles (symbols) with the local-similarity predictions (lines) at $\xi=5$, 10, 15, and 20. The model captures the primary downstream acceleration and highlights differences among converging, straight, and diverging channels at both Reynolds numbers. Convergence results from mass addition combined with area reduction, leading to a flatter core, whereas divergence offsets part of the longitudinal acceleration, creating a more peaked profile. The most noticeable discrepancies appear in the stronger diverging cases, consistent with the finite-slenderness and frozen-profile assumptions.

The transverse velocity distributions in \cref{fig:meanbased_velocity_v} provide a more sensitive comparison because the omitted term $-Q (\partial F/\partial \xi)$ appears directly in this component. The local model reproduces the sign, wall values, and principal curvature, including injection at the porous wall $\eta=1/2$, whereas the diverging cases show the largest differences. The deeper penetration of wall-normal motion in expanding channels is therefore qualitatively supported within the local-similarity approximation.

The pressure-gradient profiles ($-\partial p/\partial\xi$) for uniform injection are shown in \cref{fig:meanbased_pressure}. With $v_w$ fixed, the variations are due to taper and its interaction with the accumulating flow. In a straight channel, the gradient is nearly linear; convergence produces a concave-up distribution, whereas divergence results in a concave-down distribution as area expansion offsets part of the acceleration. The local predictions closely match the numerical trends across all cases shown, supporting the use of the outlet profile in the pressure-dependent closure without requiring an exact global similarity solution.

The pressure-gradient curves of the tapered channels cross those of the straight channel in a narrow interval near the outlet, at $\xi\approx16.5$--$17.4$ ($\xi/L\approx0.82$--$0.87$) for $|\varphi|\leqslant\SI{2}{\degree}$ and $\Rey=1000$ and 2000. This clustering follows from a small-angle expansion: to first order, the change in pressure gradient relative to the straight channel is $\varphi$ times a function of $\xi$ alone, so all small tapers cross the straight-channel curve where that function vanishes, and the residual spread reflects $O(\varphi^2)$ effects. Upstream of this point, convergence lowers, and divergence raises the pressure gradient, and the reverse occurs downstream.

Across the uniform-injection cases, the relative $L_2$ differences between the model and the laminar solutions are at most \SI{4.4}{\percent} for $u$, \SI{3.4}{\percent} for $v$, and \SI{1.6}{\percent} for $-\partial p/\partial\xi$ (\cref{tab:errors_uniform}). They generally increase with $\xi$ and with divergence, consistent with the frozen-coefficient approximation, and they remain below \SI{7.6}{\percent} in the laminar solutions at $\Rey=10^4$ and $10^5$ (\cref{app:laminar}).

\begin{figure}
    \centering
    \includegraphics{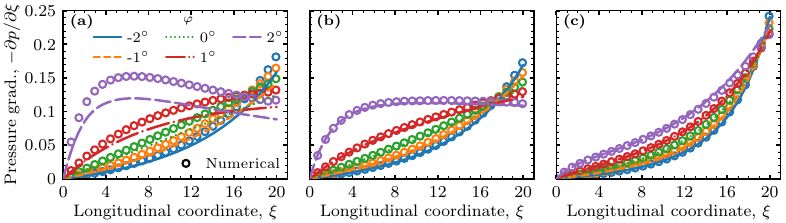}
    \caption{Pressure gradient comparison between the present model (lines) and numerical simulations (symbols) for converging ($\varphi=\SI{-2}{\degree}$ and \SI{-1}{\degree}), straight, and diverging ($\varphi=\SI{1}{\degree}$ and \SI{2}{\degree}) channels with Reynolds numbers (a)~\num{e3}, (b)~\num{e4}, and (c)~\num{e5}. Permeable channel length $L = 20$.}
    \label{fig:Pbased_pressure}
\end{figure}
\begin{figure}
    \begin{subfigure}[t]{0.31\textwidth}
        \centering
        \includegraphics{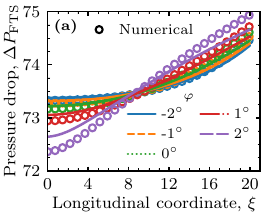}
    \end{subfigure}
    \hspace{1.1em}
    \begin{subfigure}[t]{0.31\textwidth}
        \centering
        \includegraphics{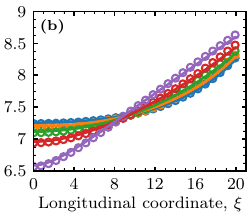}
    \end{subfigure}
    \hspace{0em}
    \begin{subfigure}[t]{0.31\textwidth}
        \centering
        \includegraphics{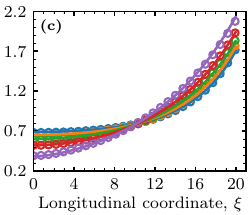}
    \end{subfigure}
    \caption{Flow through screen pressure drop comparison between the pressure-based wall injection model (lines) and numerical simulations (symbols) for converging ($\varphi=\SI{-2}{\degree}$ and \SI{-1}{\degree}), straight, and diverging ($\varphi=\SI{1}{\degree}$ and \SI{2}{\degree}) channels with Reynolds numbers (a)~\num{e3}, (b)~\num{e4}, and (c)~\num{e5}. Permeable channel length $L = 20$.}
    \label{fig:Pbased_FTSpressure}
\end{figure}

\subsection{Slender Flows With Pressure-Dependent Wall Injection\label{sec:pressure_dependent}}
We next consider pressure-dependent wall injection, which represents the operational coupling in SC-LADs. The momentum integral, \cref{eq:injection_ode}, uses the fixed outlet profile from the local problem, so this method incorporates both an integral approximation and a frozen-shape approximation. Results are presented for $\Rey=10^3$, $10^4$, and $10^5$ and for total included angles from $\varphi=\SI{-2}{\degree}$ to \SI{2}{\degree}. The higher-Reynolds-number numerical comparisons use SST RANS and therefore assess mean-flow behavior rather than the laminar analytical stress model.

\begin{figure}
    \centering
    \includegraphics{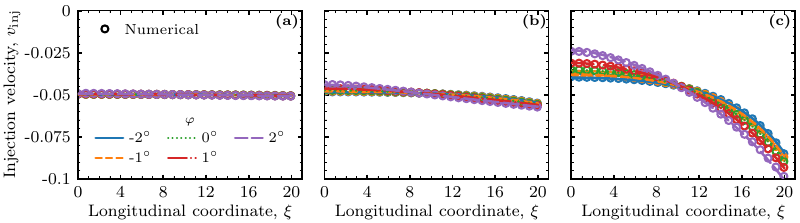}
    \caption{Injection velocity comparison between the pressure-based wall injection model (lines) and numerical simulations (symbols) for converging ($\varphi=\SI{-2}{\degree}$ and \SI{-1}{\degree}), straight, and diverging ($\varphi=\SI{1}{\degree}$ and \SI{2}{\degree}) channels with Reynolds numbers (a)~\num{e3}, (b)~\num{e4}, and (c)~\num{e5}. Permeable channel length $L = 20$.}
    \label{fig:Pbased_injection}
\end{figure}

\Cref{fig:Pbased_velocity_u,fig:Pbased_velocity_v} show the longitudinal and transverse profiles at $\xi=5$, 10, 15, and 20. The model captures the main trends across different geometries and Reynolds numbers, with visible discrepancies in more demanding cases. The longitudinal velocity increases downstream as fluid accumulates. In converging ducts, area reduction and mass addition create a flatter, accelerated core; in diverging ducts, area expansion partially offsets this acceleration, resulting in a sharper profile. The transverse profiles capture injection from the upper wall ($\eta=1/2$) and transport toward the core. Quantitatively (\cref{tab:errors_pressure}), the straight-channel longitudinal profiles agree within \SI{11}{\percent} (within \SI{0.5}{\percent} at $\Rey=10^3$), and the transverse profiles within \SI{8.3}{\percent} for all cases. The largest differences occur in the longitudinal profiles of the tapered channels upstream, \SIrange{21}{49}{\percent} at $\xi=5$, decreasing downstream to \SIrange{1}{26}{\percent} at the outlet. There, the outlet-based frozen profile is least representative, since the actual profile develops from the dead end.

The tapered geometry influences the longitudinal pressure gradient, $-\partial p/\partial\xi$, as shown in \cref{fig:Pbased_pressure}. This positive value balances longitudinal inertia and wall shear in the studied cases. Since the outlet height remains constant, diverging channels are narrowed near the dead end. As flow accumulates in this upstream area, the pressure-gradient distribution becomes more weighted upstream and takes on a concave-down shape. Conversely, converging channels have a taller upstream region, causing the gradient to steepen toward the outlet, producing a concave-up distribution. The model follows these patterns, showing larger differences at the endpoints in some low-Reynolds-number diverging cases. These differences may reflect the combined effects of neglected longitudinal diffusion, finite-slenderness entrance and exit regions, and the frozen-profile approximation. The relative difference in $-\partial p/\partial\xi$ is \SIrange{13}{22}{\percent} at $\Rey=10^3$ and at most \SI{4.5}{\percent} at $\Rey=10^4$ and $10^5$.

The flow-through-screen, $\Delta P_\fts$, shown in \cref{fig:Pbased_FTSpressure}, is given by $\Delta P_\fts=P_0-p(\xi)$. With the same outlet pressure, a larger upstream gradient in a diverging channel increases the internal pressure near the dead end, which reduces the upstream screen pressure difference. Conversely, a taller upstream section in a converging channel results in lower internal pressure there and a greater upstream screen pressure difference. For the cases shown, the maximum $\Delta P_\fts$ occurs at the outlet; typically, the capillary criterion should be applied to $\max_\xi\Delta P_\fts$ rather than assumed a priori at a single longitudinal location.

In the fixed-outlet-height and fixed-exit-flow family shown in \cref{fig:Pbased_FTSpressure}, divergence increases the outlet screen pressure difference by pushing injection further downstream. Conversely, convergence moves some wall flux upstream, lowering the predicted maximum at the outlet. This conclusion is conditional on the specific normalization and geometry used; comparing options such as equal-volume, equal-mean-height, or equal-minimum-clearance would constitute different design problems. Overall, the model reproduces $\Delta P_\fts$ within \SI{1.2}{\percent} and $v_\inj$ within \SI{1.1}{\percent} for all cases considered (\cref{tab:errors_pressure}). The $\Delta P_\fts$ curves of the tapered channels cross the straight-channel curve upstream of the outlet, so the taper that minimizes the screen pressure difference depends on the longitudinal position considered.

The injection component $v_\inj$ is negative according to the coordinate convention in \cref{eq:v_inj}; its inward magnitude $|v_\inj|$ is driven by the screen pressure difference in \cref{fig:Pbased_injection}. In straight channels, $|v_\inj|$ increases toward the outlet. Converging channels feature a lower upstream internal pressure, resulting in a larger $\Delta P_\fts$ and more fluid entering near $\xi=0$; this, combined with mass conservation, reduces the downstream injection demand. Diverging channels, with higher upstream pressure, suppress early injection, causing $|v_\inj|$ to rise more sharply near the outlet to meet the prescribed exit flow.

This redistribution becomes more pronounced as the Reynolds number increases. At $\Rey=10^3$, the differences between geometries are mild, whereas the $\Rey=10^5$ calculations show stronger curvature, reduced upstream injection, and larger outlet magnitudes in diverging channels. This pattern arises from the combined effects of the internal pressure field, the total-flow constraint, and the increasing contribution of quadratic screen resistance, rather than from the Forchheimer term alone. The RANS comparison supports the overall trend while acknowledging model discrepancies at the highest Reynolds number.

\begin{figure}
    \centering
    \begin{subfigure}[t]{0.46\textwidth}
         \includegraphics{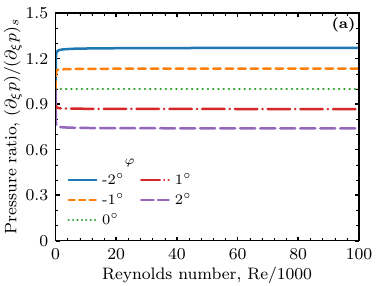}
    \end{subfigure}
    \hspace{0.5em}
    \begin{subfigure}[t]{0.42\textwidth}
         \includegraphics{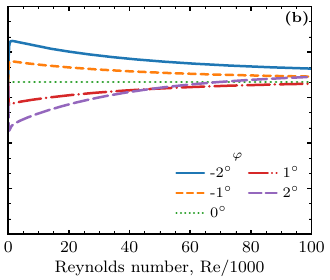}
    \end{subfigure}
    \caption{Longitudinal pressure gradient (scaled by straight channel results) for converging ($\varphi=\SI{-2}{\degree}$ and \SI{-1}{\degree}), straight, and diverging ($\varphi=\SI{1}{\degree}$ and \SI{2}{\degree}) channels as a function of the Reynolds number. Permeable channel length $L = 20$. (a) Uniform wall injection-based model; (b) Pressure-based wall injection model.}
    \label{fig:DP_reynolds_g}
\end{figure}

\subsection{Parametric Scaling of the Pressure Field\label{sec:scaling}}
To summarize the taper effect, the pressure gradient in \cref{fig:DP_reynolds_g} is normalized by its value in a straight channel at the same Reynolds number. A linear Reynolds-number axis is used to align with typical engineering flow-rate correlations~\citep{hartwig_liquid_2016}. In cases of uniform injection, this ratio remains nearly constant across the Reynolds number over the plotted range. For pressure-dependent injection, the ratios are more sensitive at lower Reynolds numbers but tend to equal one as the quadratic resistance of the screen becomes more significant. \Cref{fig:DP_reynolds_g}b suggests that, at each Reynolds number, a particular taper minimizes the pressure gradient relative to the straight channel. The locus of these optimum angles in the $(\varphi,\Rey)$ plane would provide a design map for the lowest pressure drop; obtaining it requires a finer parametric sweep and is left for future work.

\begin{figure}
    \centering
    \begin{subfigure}[t]{0.46\textwidth}
        \includegraphics{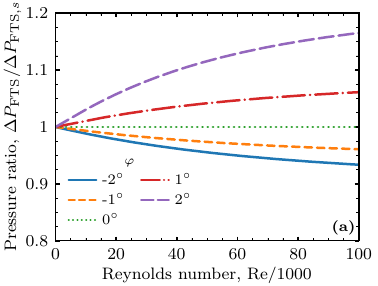}
    \end{subfigure}
    \hspace{0.5em}
    \begin{subfigure}[t]{0.46\textwidth}
        \includegraphics{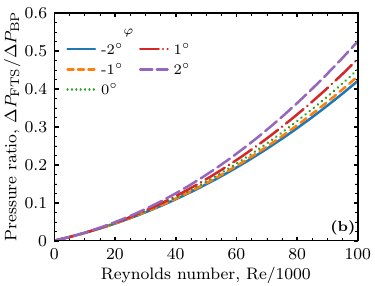}
    \end{subfigure}    
        \caption{Flow through screen pressure drop pressure for converging ($\varphi=-\SI{1}{\degree}$), straight, and diverging ($\varphi=\SI{1}{\degree}$) channels as a function of the Reynolds number. Permeable channel length $L = 20$. (a)~Scaled by straight channel results; (b)~the bubble point pressure}
    \label{fig:Pbased_DPFTS_reynolds}
\end{figure}

This redistribution of internal pressure influences the maximum screen pressure difference. \Cref{fig:Pbased_DPFTS_reynolds}a shows $\max_\xi\Delta P_\fts$ normalized by the maximum in a straight channel. In the fixed-outlet-height group, diverging channels exceed unity as injection moves closer to the outlet, while converging channels drop below one as more flux enters upstream. The gap between the curves widens with increasing Reynolds number in the present model.

To assess the capillary margin, \cref{fig:Pbased_DPFTS_reynolds}b shows the maximum predicted value scaled by $\Delta P_\bp=\SI{2115}{\pascal}$ for the $200\times1400$ screen used in the primary cryogenic calculations~\citep{mcquillen_porous_2012}. The ratio $\max_\xi\Delta P_\fts/\Delta P_\bp$ approaches unity as the modeled pressure demand nears the nominal bubble point; gas breakthrough itself is not modeled. The curves increase nonlinearly as inertial screen resistance becomes more significant. Under the specified geometry, screen, and flow conditions, divergence reaches a certain capillary-margin ratio at a lower exit Reynolds number compared to the straight channel, whereas convergence maintains a larger predicted margin.

\subsection{Geometric Constraints and Maximum Taper Angles}
In addition to the small-slope requirement, the geometry must also ensure that $H(\xi)>0$. With the fixed outlet height, the height varies linearly from the upstream dead end to the outlet, \cref{eq:height}. Converging channels feature a taller upstream section, while diverging channels become narrower toward $\xi=0$. If the positive divergence angle is too large, \cref{eq:height} results in zero or negative height upstream. This represents a geometric limit; stricter validity limits can arise from finite slope, local reverse flow, or the breakdown of the two-dimensional slender approximation.

\begin{figure}
    \centering
    \includegraphics{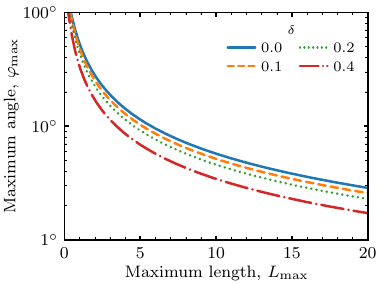}
    \caption{Maximum channel angle ($\varphi_{\max}$) as a function of the maximum channel length ($L_{\max}$) for diverging channels with selected upstream height ($\delta$).}
    \label{fig:channel_angle_max}
\end{figure}

To define this constraint more clearly, we specify the minimum scaled height at the dead-end as a small clearance parameter, $\delta = H(0)$. The maximum taper angle is consequently constrained by the total dimensionless channel length, $L_{\max}$, as

\begin{equation}\label{eq:max_angle}
    \varphi_{\max}=2\tan^{-1}\left(\frac{1-\delta}{2L_{\max}}\right).
\end{equation}
This expression follows from $H(0)=1-2L_{\max}\tan(\varphi_{\max}/2)$. \Cref{fig:channel_angle_max} shows the limit for different clearances. As the channel length extends, the maximum allowed total included angle decreases. A usable geometry must also satisfy the small-slope condition $|dH/d\xi|=2|\tan(\varphi/2)|\ll1$.

\section{Conclusion}
This study introduces a simplified model for incompressible viscous flow within a slender, variable-height channel, incorporating injection through one wall. It uses a frozen-coefficient local-similarity equation that combines Berman-type injection with Williams's non-parallel scaling. The outlet profile completes a corrected Kármán-Pohlhausen momentum equation accounting for pressure-dependent injection. This closure eliminates the need for a geometry-independent fitted velocity polynomial in tapered cases, but it remains approximate when the profile evolves longitudinally, and the Darcy-Forchheimer coefficients are empirical.

The Berman and impermeable slender-wedge limits are consistently recovered, and comparisons with published data and two-dimensional calculations reproduce the principal pressure trends and profiles across the cases considered. Profile deformation depends on $B$, $\Rey_w$, and $Q$. Convergence results in a flatter, faster-moving core through area reduction and mass addition, whereas divergence partially offsets convective acceleration, producing a more peaked profile with a larger near-wall momentum deficit. The comparisons at $\Rey=10^4$ and $10^5$ for pressure-dependent injection are SST-RANS mean-flow assessments.

Quantitatively, the local-similarity model reproduces the laminar uniform-injection solutions within \SI{4.4}{\percent} ($u$), \SI{3.4}{\percent} ($v$), and \SI{1.6}{\percent} ($-\partial p/\partial\xi$) at $\Rey=10^3$ and $2\times10^3$, and within \SI{7.6}{\percent} at $\Rey=10^4$ and $10^5$. For pressure-dependent injection, the quantities that govern the capillary margin are reproduced closely: $\Delta P_\fts$ within \SI{1.2}{\percent} and $v_\inj$ within \SI{1.1}{\percent} for all cases. The pressure gradient agrees within \SI{4.5}{\percent} at $\Rey=10^4$ and $10^5$ and within \SIrange{13}{22}{\percent} at $\Rey=10^3$. The longitudinal profiles of tapered channels show the largest local differences near the dead end, where the outlet-based frozen profile is least representative.

Injection raises the shear at the solid wall and lowers it at the porous wall, and the transverse momentum it adds suppresses the reverse flow predicted for impermeable diverging channels. Taper redistributes the pressure field about a nearly fixed crossing point at $\xi/L\approx0.8$--$0.9$: convergence lowers the upstream pressure gradient and raises it near the outlet, and divergence does the opposite. Through the screen law, this redistribution moves the wall flux upstream (convergence) or downstream (divergence), and the effect strengthens with $\Rey$ as the inertial screen resistance grows.

The pressure-dependent SC-LAD calculations mainly depend on the fixed outlet height. In a diverging channel, constriction near the dead end causes a significant upstream pressure buildup, increasing local internal pressure, suppressing upstream injection, and shifting wall flux toward the outlet. Conversely, a converging channel has a taller upstream section with lower internal pressure, creating a greater upstream screen pressure difference and shifting part of the injection upstream.

Scaling the predicted maximum screen pressure difference by the specified \SI{2115}{\pascal} bubble point shows that, for the modeled $200\times1400$ screen and its geometry family, divergence reaches a capillary-margin ratio at a lower exit Reynolds number compared to a straight channel. In contrast, modest convergence allows for a larger predicted margin. Constraints on positive height and small slope also restrict acceptable divergence. The results identify convergence as a useful passive redistribution method within the given constraints. Limitations remain, including the frozen-profile and slender approximations, neglect of sidewalls and screen anisotropy, and reliance on RANS instead of a turbulence-consistent analytical closure at high Reynolds numbers.

\begin{bmhead}[Acknowledgments]{Present address for Matthew Taliaferro: Revel Software Corporation, Los Angeles, CA, USA.}
\end{bmhead}

\begin{bmhead}[Funding]{This research received no specific grant from any funding agency, commercial or not-for-profit sectors.}
\end{bmhead}

\begin{bmhead}[Declaration of interests]{The authors report no conflict of interest.}
\end{bmhead}

\begin{bmhead}[Data availability statement]{The data underlying this article are available from the corresponding author upon reasonable request.}
\end{bmhead}

\clearpage
\appendix

\section{Model-to-CFD error measures\label{app:errors}}
The agreement between the analytical models and the numerical solutions is quantified with the relative $L_2$ norm
\begin{equation}\label{eq:error_norm}
    E = \frac{\lVert f_\text{CFD} - f_\text{model} \rVert_2}{\lVert f_\text{CFD} \rVert_2},
\end{equation}
where the model solution is linearly interpolated onto the numerical sampling points. For the velocity profiles, $f$ is $u$ or $v$ sampled across the channel at $\xi=5$, 10, 15, and 20; for the longitudinal quantities, $f$ is $-\partial p/\partial\xi$ along the centerline, $\Delta P_\fts$, or $v_\inj$, evaluated over $0\leqslant\xi\leqslant L$. Because $\Delta P_\fts$ includes the large pressure drop across the screen, its relative error is small by construction and should be read together with the pressure-gradient error.

\Cref{tab:errors_uniform} lists the errors for uniform wall injection and \cref{tab:errors_pressure} those for pressure-dependent injection. For uniform injection, the errors generally grow with $\xi$ and are largest for $\varphi=\SI{2}{\degree}$, consistent with the neglected non-similarity term \cref{eq:nonsimilarity_term}. For pressure-dependent injection, the longitudinal-velocity errors of the tapered channels are largest near the dead end ($\xi=5$) and decrease downstream, reflecting the outlet-based frozen profile, whereas the screen pressure difference and injection velocity are reproduced within approximately \SI{1}{\percent}.

\begin{table}[!hb]
  \begin{center}
  \def~{\hphantom{0}}
  \footnotesize
  \setlength{\tabcolsep}{4pt}
  \begin{tabular}{rrrrrrrrrrr}
    \mcc{1}{$\varphi$} & \mcc{1}{$\Rey$} & \mcc{1}{$u(5)$} & \mcc{1}{$u(10)$} & \mcc{1}{$u(15)$} & \mcc{1}{$u(20)$} & \mcc{1}{$v(5)$} & \mcc{1}{$v(10)$} & \mcc{1}{$v(15)$} & \mcc{1}{$v(20)$} & \mcc{1}{$-\partial p/\partial\xi$} \\[5pt]
    & $10^3$ & 0.63 & 0.92 & 1.31 & 1.96 & 0.72 & 1.72 & 3.18 & 2.59 & 1.61 \\
    \SI{-2}{\degree} & $10^4$ & 0.77 & 1.10 & 1.58 & 2.37 & 0.65 & 1.51 & 2.88 & 1.52 & 1.80 \\
     & $10^5$ & 0.73 & 1.12 & 1.61 & 2.36 & 0.56 & 1.38 & 2.67 & 0.96 & 2.07 \\[3pt]
    & $10^3$ & 0.34 & 0.55 & 0.78 & 1.23 & 0.41 & 0.96 & 1.65 & 1.12 & 0.98 \\
    \SI{-1}{\degree} & $10^4$ & 0.45 & 0.69 & 0.99 & 1.57 & 0.35 & 0.81 & 1.43 & 2.55 & 1.05 \\
     & $10^5$ & 0.45 & 0.72 & 1.03 & 1.59 & 0.31 & 0.74 & 1.31 & 2.46 & 1.25 \\[3pt]
     & $10^3$ & 0.05 & 0.05 & 0.05 & 0.26 & 0.03 & 0.03 & 0.03 & 2.24 & 0.48 \\
    \SI{0}{\degree} & $10^4$ & 0.11 & 0.11 & 0.11 & 0.35 & 0.04 & 0.05 & 0.05 & 3.31 & 0.46 \\
     & $10^5$ & 0.18 & 0.18 & 0.18 & 0.40 & 0.07 & 0.07 & 0.07 & 3.51 & 0.52 \\[3pt]
     & $10^3$ & 0.43 & 0.80 & 1.16 & 1.42 & 0.73 & 1.25 & 1.62 & 3.17 & 0.58 \\
    \SI{1}{\degree} & $10^4$ & 0.62 & 1.20 & 1.73 & 2.14 & 0.61 & 0.98 & 1.24 & 3.38 & 0.73 \\
     & $10^5$ & 0.75 & 1.41 & 1.95 & 2.42 & 0.54 & 0.87 & 1.11 & 3.46 & 0.73 \\[3pt]
     & $10^3$ & 1.27 & 2.26 & 3.03 & 3.61 & 2.05 & 2.64 & 2.83 & 3.38 & 0.83 \\
    \SI{2}{\degree} & $10^4$ & 2.31 & 3.98 & 5.21 & 6.08 & 1.51 & 1.97 & 2.39 & 3.36 & 1.15 \\
     & $10^5$ & 2.82 & 4.87 & 6.44 & 7.53 & 1.33 & 2.10 & 2.94 & 3.98 & 1.24 \\
  \end{tabular}
  \caption{Relative $L_2$ error (\%) between the uniform wall injection-based model and the laminar numerical solutions. $\Rey=10^4$ and $10^5$ correspond to the laminar solutions of \cref{app:laminar}.}
  \label{tab:errors_uniform}
  \end{center}
\end{table}

\begin{table}
  \begin{center}
  \def~{\hphantom{0}}
  \footnotesize
  \setlength{\tabcolsep}{4pt}
  \begin{tabular}{rrrrrrrrrrrrr}
    \mcc{1}{$\varphi$} & \mcc{1}{$\Rey$} & \mcc{1}{$u(5)$} & \mcc{1}{$u(10)$} & \mcc{1}{$u(15)$} & \mcc{1}{$u(20)$} & \mcc{1}{$v(5)$} & \mcc{1}{$v(10)$} & \mcc{1}{$v(15)$} & \mcc{1}{$v(20)$} & \mcc{1}{$-\partial p/\partial\xi$} & \mcc{1}{$\Delta P_\fts$} & \mcc{1}{$v_\inj$} \\[5pt]
     & $10^3$ & 46.06 & 31.01 & 15.57 & 2.24 & 1.62 & 0.81 & 1.64 & 2.00 & 13.36 & 0.06 & 0.06 \\
    \SI{-2}{\degree} & $10^4$ & 43.04 & 28.93 & 14.26 & 5.20 & 1.64 & 1.08 & 1.51 & 2.37 & 3.91 & 0.18 & 0.17 \\
     & $10^5$ & 42.83 & 29.92 & 16.79 & 9.74 & 1.58 & 1.41 & 2.02 & 2.60 & 2.86 & 0.80 & 0.55 \\[5pt]
     & $10^3$ & 23.08 & 15.46 & 7.69 & 1.51 & 1.01 & 0.32 & 0.67 & 0.81 & 13.99 & 0.07 & 0.07 \\
    \SI{-1}{\degree} & $10^4$ & 21.88 & 14.54 & 7.16 & 5.69 & 0.89 & 0.38 & 0.43 & 1.28 & 4.25 & 0.20 & 0.19 \\
     & $10^5$ & 22.25 & 16.62 & 11.54 & 9.92 & 0.87 & 0.69 & 1.08 & 1.51 & 2.80 & 0.78 & 0.53 \\[5pt]
     & $10^3$ & 0.22 & 0.23 & 0.28 & 0.44 & 0.09 & 0.06 & 0.15 & 1.26 & 15.22 & 0.09 & 0.09 \\
    \SI{0}{\degree} & $10^4$ & 0.62 & 0.45 & 3.04 & 6.94 & 0.22 & 0.12 & 0.59 & 0.91 & 4.50 & 0.22 & 0.21 \\
     & $10^5$ & 2.45 & 6.88 & 9.32 & 10.99 & 0.49 & 0.60 & 0.44 & 0.58 & 2.09 & 0.60 & 0.39 \\[5pt]
     & $10^3$ & 23.72 & 15.52 & 7.55 & 1.20 & 1.66 & 0.68 & 0.78 & 2.20 & 17.28 & 0.13 & 0.13 \\
    \SI{1}{\degree} & $10^4$ & 22.11 & 14.10 & 8.34 & 10.01 & 1.96 & 1.12 & 1.49 & 2.26 & 4.44 & 0.24 & 0.23 \\
     & $10^5$ & 21.50 & 14.55 & 11.74 & 14.84 & 2.16 & 2.41 & 2.46 & 2.60 & 0.28 & 0.08 & 0.05 \\[5pt]
     & $10^3$ & 48.74 & 31.40 & 15.08 & 3.36 & 6.02 & 3.82 & 2.34 & 2.83 & 21.67 & 0.24 & 0.24 \\
    \SI{2}{\degree} & $10^4$ & 46.71 & 28.91 & 15.13 & 17.89 & 7.63 & 5.53 & 6.30 & 6.80 & 3.14 & 0.25 & 0.24 \\
     & $10^5$ & 46.39 & 28.48 & 17.97 & 25.81 & 7.99 & 8.20 & 8.07 & 8.27 & 4.31 & 1.20 & 1.02 \\
  \end{tabular}
  \caption{Relative $L_2$ error (\%) between the pressure-based wall injection model and the numerical solutions (laminar at $\Rey=10^3$; SST RANS at $\Rey=10^4$ and $10^5$).}
  \label{tab:errors_pressure}
  \end{center}
\end{table}

\section{Laminar uniform-injection solutions at high Reynolds number\label{app:laminar}}
To separate the error of the frozen-coefficient local-similarity approximation from that of turbulence modeling, the uniform-injection cases of \cref{sec:results} are also computed with the laminar Navier-Stokes equations at $\Rey=10^4$ and $10^5$. These flows would be turbulent in practice and are not intended to represent the physical system; because they share the molecular stress model of the analytical problem, they test the local-similarity approximation at wall Reynolds numbers $\Rey_w=\Rey/L$ of 500 and 5000, well beyond those of the laminar cases in the main text. The analytical solutions at these Reynolds numbers are obtained by continuation in $\Rey$, using the solution at the next lower Reynolds number at the same $\xi$ as the initial guess, which is required for convergence of the boundary-value problem.

\begin{figure}
    \centering
    \includegraphics{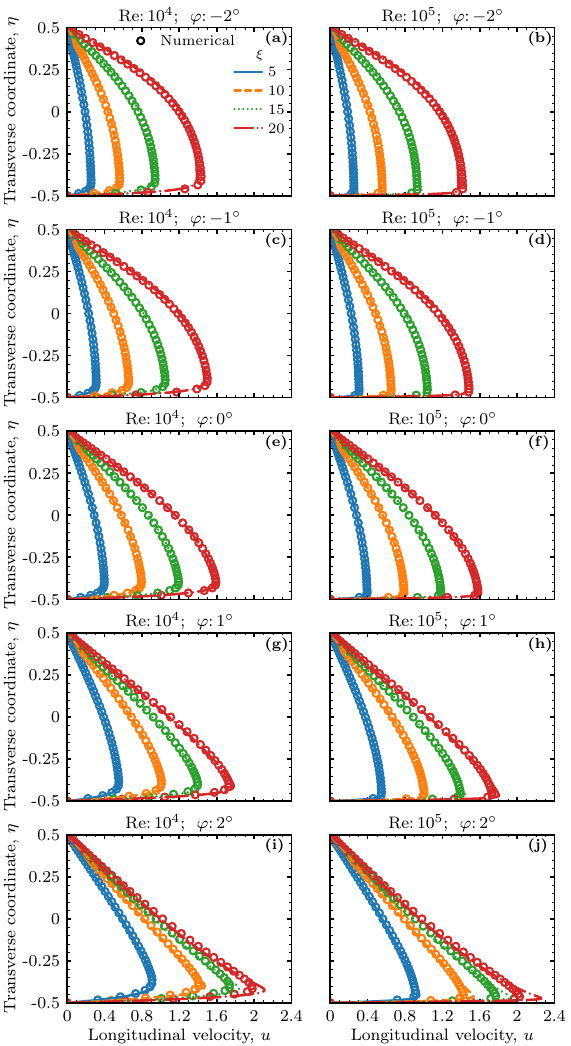}
    \caption{Longitudinal velocity comparison between the uniform wall injection-based model (lines) and laminar numerical solutions (symbols) with (a)-(b)~$\varphi=\SI{-2}{\degree}$ (first row), (c)-(d)~$\varphi=\SI{-1}{\degree}$ (second row), (e)-(f)~$\varphi=\SI{0}{\degree}$ (third row), (g)-(h)~$\varphi=\SI{1}{\degree}$ (fourth row), (i)-(j)~$\varphi=\SI{2}{\degree}$ (fifth row). (a), (c), (e), (g), and (i)~$\Rey = 10^4$ (first column); (b), (d), (f), (h), and (j)~$\Rey = 10^5$ (second column). Permeable channel length $L = 20$.}
    \label{fig:approx_meanbased_velocity_u}
\end{figure}

\begin{figure}
    \centering
    \includegraphics{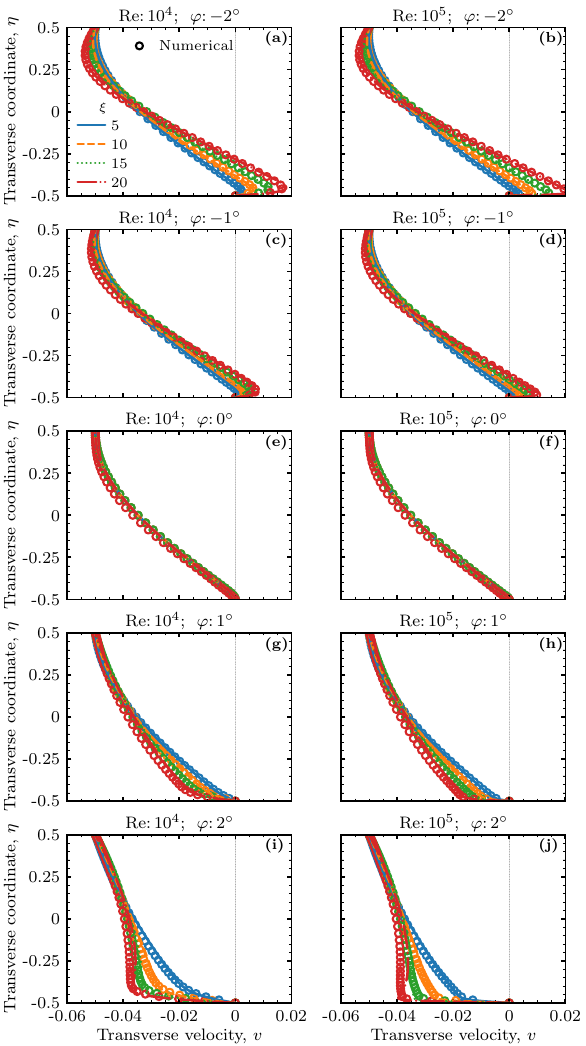}
    \caption{Transverse velocity comparison between the uniform wall injection-based model (lines) and laminar numerical solutions (symbols) with (a)-(b)~$\varphi=\SI{-2}{\degree}$ (first row), (c)-(d)~$\varphi=\SI{-1}{\degree}$ (second row), (e)-(f)~$\varphi=\SI{0}{\degree}$ (third row), (g)-(h)~$\varphi=\SI{1}{\degree}$ (fourth row), (i)-(j)~$\varphi=\SI{2}{\degree}$ (fifth row). (a), (c), (e), (g), and (i)~$\Rey = 10^4$ (first column); (b), (d), (f), (h), and (j)~$\Rey = 10^5$ (second column). Permeable channel length $L = 20$.}
    \label{fig:approx_meanbased_velocity_v}
\end{figure}

\begin{figure}
    \centering
    \includegraphics{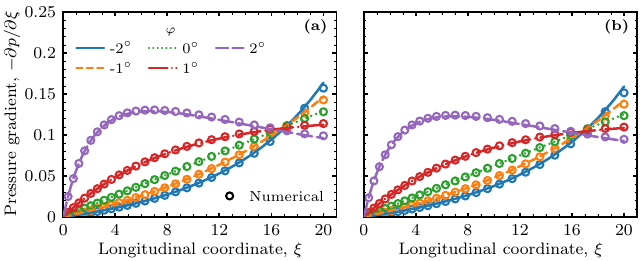}
    \caption{Pressure gradient comparison between the uniform wall injection-based model (lines) and laminar numerical solutions (symbols) for converging ($\varphi=\SI{-2}{\degree}$ and \SI{-1}{\degree}), straight, and diverging ($\varphi=\SI{1}{\degree}$ and \SI{2}{\degree}) channels with Reynolds numbers (a)~$10^4$ and (b)~$10^5$. Permeable channel length $L = 20$.}
    \label{fig:approx_meanbased_pressure}
\end{figure}

\Cref{fig:approx_meanbased_velocity_u,fig:approx_meanbased_velocity_v,fig:approx_meanbased_pressure} show the longitudinal velocity, transverse velocity, and pressure gradient, respectively. The trends identified at $\Rey=\num{1000}$ and $\num{2000}$ persist: convergence flattens the core and divergence produces a more peaked profile, and the pressure-gradient curves cross that of the straight channel at $\xi/L\approx0.81$--$0.86$. The errors (\cref{tab:errors_uniform}) increase moderately with $\Rey$, mainly for $\varphi=\SI{2}{\degree}$, where the longitudinal-velocity error at the outlet reaches \SI{7.5}{\percent} at $\Rey=10^5$; for all other cases, the errors remain below \SI{4}{\percent}. The local-similarity closure therefore remains accurate at high wall Reynolds numbers in the absence of turbulence, so the larger differences observed for pressure-dependent injection at $\Rey=10^4$ and $10^5$ arise mainly from the frozen outlet profile, the non-uniform injection, and the turbulent stresses in the RANS solutions rather than from the local-similarity approximation itself.


\FloatBarrier

\end{document}